\pdftrailerid{}
\documentclass{article}

\usepackage{microtype}
\usepackage{graphicx}
\usepackage{subfigure}
\usepackage{booktabs}
\usepackage{xcolor}
\usepackage{hyperref}

\usepackage[preprint]{icml2027}
\makeatletter\renewcommand{\ICML@preprint}{\textit{Preprint.}}\makeatother

\usepackage{amsmath}
\usepackage{amssymb}
\usepackage{mathtools}
\usepackage{amsthm}
\usepackage[capitalize,noabbrev]{cleveref}
\crefname{appendix}{Appendix}{Appendices}
\Crefname{appendix}{Appendix}{Appendices}
\usepackage{multirow}
\usepackage{enumitem}
\usepackage{xspace}
\usepackage{algorithm}
\usepackage{algorithmic}
\usepackage{balance}

\AtBeginDocument{%
  \hypersetup{pdfinfo={},pdfauthor={},pdftitle={},pdfsubject={},pdfkeywords={},pdfcreator={},pdfproducer={}}%
}
\theoremstyle{plain}
\newtheorem{proposition}{Proposition}

\newcommand{\NTasksTotal}{117}
\newcommand{\NFamilies}{12}
\newcommand{\NDesigner}{25}
\newcommand{\NCertified}{92}

\newcommand{\NSizTasks}{36}

\newcommand{\NSizFamilies}{6}
\newcommand{\NSizAll}{92}
\newcommand{\NDevTasks}{24}
\newcommand{\NHeld}{59}
\newcommand{\NHeldRobust}{35}
\newcommand{\NHeldNominal}{24}
\newcommand{\NHeldFamilies}{12}
\newcommand{\NHeldTemplates}{27}
\newcommand{\NHeldRefined}{36}
\newcommand{\NHeldUnrefined}{23}
\newcommand{\NTemplates}{28}
\newcommand{\NExploreEvals}{17{,}390}
\newcommand{\NPVT}{45}
\newcommand{\BudgetCalls}{12}
\newcommand{\BudgetSims}{300}
\newcommand{\BudgetSimsRobustEte}{600}
\newcommand{\VOneMinDist}{0.1000}

\newcommand{\ArchiveNNSpacing}{0.0958}
\newcommand{\ArchiveNNSpacingMin}{0.0282}
\newcommand{\ArchiveNNSpacingMax}{0.1698}
\newcommand{\NGymTasks}{31}
\newcommand{\NGymTopologies}{16}
\newcommand{\NGymRobust}{15}
\newcommand{\NGymRelaxed}{24}

\newcommand{\NGymPilotTopologies}{2}
\newcommand{\NHeldAppSmallGain}{3}
\newcommand{\HeldAppGainMin}{0.0010}
\newcommand{\HeldAppGainMax}{0.0301}
\newcommand{\NatSpectraClosure}{63.56\%}
\newcommand{\NatSpectraTtsuccess}{92.37\%}
\newcommand{\NatSpectraPvtsuccess}{51.43\%}

\newcommand{\NatSpectraClosureCI}{[50.91, 77.91]}

\newcommand{\NatSpectraPVTViol}{0.2326}

\newcommand{\NatSpectraCalls}{3.69}

\newcommand{\NatAnalogCoderClosure}{33.90\%}

\newcommand{\NatAnalogCoderSims}{38.67}

\newcommand{\NatAnalogCoderCalls}{9.81}

\newcommand{\NatAdoLlmClosure}{59.32\%}

\newcommand{\NatAdoLlmPvtsuccess}{45.71\%}

\newcommand{\NatAdoLlmPVTViol}{0.4575}

\newcommand{\NatAdoLlmCalls}{4.58}

\newcommand{\NatAnaFlowClosure}{48.31\%}

\newcommand{\NatArtisanTtsuccess}{75.42\%}
\newcommand{\NatArtisanPvtsuccess}{34.29\%}

\newcommand{\NatArtisanPVTViol}{0.3948}

\newcommand{\NatAutoSizerTtsuccess}{87.29\%}

\newcommand{\NatAtlasClosure}{22.88\%}

\newcommand{\NatGlovaClosure}{42.37\%}

\newcommand{\NatGlovaPvtsuccess}{20.00\%}

\newcommand{\NatCmaesClosure}{40.68\%}

\newcommand{\NatAdoLlmTaskWins}{11}
\newcommand{\NatAdoLlmTaskTies}{41}
\newcommand{\NatAdoLlmTaskLosses}{7}

\newcommand{\NatArtisanP}{0.0198}

\newcommand{\FixSpectraClosure}{61.02\%}

\newcommand{\FixSpectraPvtsuccess}{51.43\%}

\newcommand{\FixSpectraClosureCI}{[48.65, 75.44]}
\newcommand{\FixSpectraTTViol}{0.0343}

\newcommand{\FixSpectraKTok}{21.51}
\newcommand{\FixSpectraWall}{4.60}

\newcommand{\FixAdoLlmClosure}{63.28\%}

\newcommand{\FixAdoLlmPvtsuccess}{50.48\%}

\newcommand{\FixGlovaClosure}{60.45\%}

\newcommand{\FixGlovaPvtsuccess}{52.38\%}

\newcommand{\FixAnalogCoderP}{\ensuremath{<0.0001}}

\newcommand{\FixAtlasP}{\ensuremath{<0.0001}}

\newcommand{\FixTpeP}{0.0126}

\newcommand{\FixAdoLlmDiff}{-2.26}
\newcommand{\FixAdoLlmDiffCI}{[-11.87, +8.33]}

\newcommand{\FixGlovaDiff}{+0.56}
\newcommand{\FixGlovaDiffCI}{[-13.33, +17.46]}

\newcommand{\EteSpectraClosure}{37.85\%}

\newcommand{\EteDirectClosure}{50.85\%}

\newcommand{\BbFtHaikuSpectraClosure}{52.54\%}

\newcommand{\BbFtOpusSpectraClosure}{64.41\%}

\newcommand{\BbFtOpusSpectraPVTViol}{0.1978}

\newcommand{\BbFtOpusAnaFlowClosure}{62.71\%}

\newcommand{\BbFtOpusAutoSizerClosure}{59.32\%}

\newcommand{\BbEteOpusSpectraClosure}{72.88\%}

\newcommand{\BbEteOpusSpectraPvtsuccess}{71.43\%}

\newcommand{\BbEteOpusSpectraPVTViol}{0.4777}

\newcommand{\BbEteOpusDirectPVTViol}{0.9495}

\newcommand{\BbFtSonnetSpectraClosure}{59.32\%}

\newcommand{\BbEteSonnetSpectraClosure}{32.20\%}

\newcommand{\GymSpectraClosure}{48.39\%}
\newcommand{\GymSpectraTtsuccess}{82.80\%}

\newcommand{\GymAutoSizerClosure}{64.52\%}

\newcommand{\GymAtlasClosure}{6.45\%}

\newcommand{\GymTpeClosure}{23.66\%}

\newcommand{\GymCmaesClosure}{17.20\%}

\newcommand{\GymAutoSizerP}{0.0901}

\newcommand{\GymAtlasP}{\ensuremath{<0.0001}}

\newcommand{\GymTpeP}{0.0363}

\newcommand{\GymCmaesP}{0.0018}

\newcommand{\FixAblThreeSpectraClosure}{61.02\%}

\newcommand{\FixAblThreeSpectraSims}{197.08}

\newcommand{\FixAblThreeNoIntentSims}{211.50}

\newcommand{\FixFloorRandomClosure}{7.34\%}

\newcommand{\PvtAblEPvtFixedPvtsuccess}{25.71\%}

\newcommand{\PvtAblEPvtClassicPvtsuccess}{40.95\%}

\newcommand{\PvtAblEPvtTTGatePvtsuccess}{23.81\%}

\newcommand{\PvtAblEPvtFullPvtsuccess}{12.38\%}

\newcommand{\PvtAblEPvtFixedP}{0.0009}

\newcommand{\PvtAblEPvtClassicP}{0.0313}

\newcommand{\PvtAblEPvtTTGateP}{0.0004}

\newcommand{\PvtAblEPvtFullP}{\ensuremath{<0.0001}}

\newcommand{\BbEteOpusSonnetSpectraGain}{40.68}

\newcommand{\FixAblThreeMinDrop}{1.13}
\newcommand{\FixAblThreeMaxDrop}{3.95}
\newcommand{\NRunCells}{5{,}547}
\newcommand{\NLLMCallsTotal}{23{,}008}
\newcommand{\NTokensTotal}{160.38\,M}
\newcommand{\NSimUnitsTotal}{1{,}367{,}276}

\newcommand{\NWallHoursTotal}{607}

\newcommand{\ProtoAdoLlmExchange}{47.14\%}
\newcommand{\ProtoAdoLlmFixed}{45.71\%}

\newcommand{\ProtoAdoLlmDelta}{+1.43}

\newcommand{\ProtoAutoSizerDelta}{+10.00}

\newcommand{\ProtoAtlasDelta}{+7.14}

\newcommand{\ProtoGlovaExchange}{52.86\%}
\newcommand{\ProtoGlovaFixed}{20.00\%}

\newcommand{\ProtoGlovaDelta}{+32.86}
\newcommand{\ProtoGlovaPHolm}{0.0001}

\newcommand{\ProtoTpeFull}{1.43\%}

\newcommand{\ProtoTpeDelta}{+12.86}

\newcommand{\ProtoCmaesDelta}{+8.57}

\newcommand{\ProtoExtMeanExchange}{36.43\%}
\newcommand{\ProtoExtMeanFixed}{27.50\%}
\newcommand{\NCacheResponses}{32{,}460}
\newcommand{\NCacheToolMarkup}{3}
\newcommand{\NCacheScratchpad}{5}
\newcommand{\FacFPromEEPvt}{50.48\%}

\newcommand{\FacFEEOnlyPvt}{37.14\%}

\newcommand{\FacFEarlyExitNoPromDiff}{+13.33}

\newcommand{\FacFEarlyExitNoPromP}{0.0020}

\newcommand{\FacFPromNoEarlyExitDiff}{+18.10}

\newcommand{\FacFPromNoEarlyExitP}{0.0294}

\newcommand{\FacFPromWithEarlyExitDiff}{+13.33}

\newcommand{\FacFPromWithEarlyExitP}{0.0313}

\newcommand{\FacFMainEarlyExitDiff}{+10.95}

\newcommand{\FacFMainEarlyExitP}{0.0030}
\newcommand{\FacFMainPromDiff}{+15.71}

\newcommand{\FacFMainPromP}{0.0024}
\newcommand{\FacFInteractionDiff}{-4.76}

\newcommand{\FacFInteractionP}{0.5034}

\newcommand{\TmplFixAnaFlowP}{0.0181}

\newcommand{\RankFixSpectraFirst}{24.78\%}

\newcommand{\RankFixAdoLlmFirst}{28.00\%}

\newcommand{\RankFixGlovaFirst}{47.23\%}

\newcommand{\SensFixTasks}{46}
\newcommand{\SensFixSpectra}{55.80\%}

\newcommand{\SensFixAdoLlm}{57.97\%}

\newcommand{\SensFixGlova}{60.14\%}

\newcommand{\VerUnitsPvtArmPvtTTGate}{199.05}

\newcommand{\GymSpectraClosedIntentPct}{80.00\%}
\newcommand{\CxDesigns}{100}
\newcommand{\CxFailDesigns}{59}
\newcommand{\CxPriorFirstFail}{3.53}

\newcommand{\CxRhoTwo}{0.3902}

\newcommand{\CxRhoEight}{0.7350}
\newcommand{\CxForecastFirstFailEight}{2.09}
\newcommand{\CxPriorFirstFailHeldEight}{2.82}

\newcommand{\McSamples}{100}
\newcommand{\McSpectraDesigns}{17}
\newcommand{\McSpectraYield}{69.29\%}
\newcommand{\McSpectraGeNinety}{9}

\newcommand{\McCommonGlovaN}{10}
\newcommand{\McCommonGlovaSpectra}{56.70\%}
\newcommand{\McCommonGlovaRow}{59.10\%}

\newcommand{\McCommonAdoLlmN}{12}
\newcommand{\McCommonAdoLlmSpectra}{67.75\%}
\newcommand{\McCommonAdoLlmRow}{69.08\%}

\newcommand{\McCommonAdoLlmNonLatchSpectra}{87.78\%}
\newcommand{\McCommonAdoLlmNonLatchRow}{89.11\%}
\newcommand{\McCommonAnaFlowN}{10}
\newcommand{\McCommonAnaFlowSpectra}{62.40\%}
\newcommand{\McCommonAnaFlowRow}{64.70\%}

\newcommand{\McCommonAutoSizerN}{8}
\newcommand{\McCommonAutoSizerSpectra}{53.00\%}
\newcommand{\McCommonAutoSizerRow}{54.37\%}

\newcommand{\McLatchYieldMin}{7.67\%}
\newcommand{\McLatchYieldMax}{9.33\%}
\newcommand{\DevTpeCells}{21}
\newcommand{\DevTpeClosed}{17}
\newcommand{\DevTpeClosure}{80.95\%}
\newcommand{\DevLhsCells}{22}
\newcommand{\DevLhsClosed}{15}
\newcommand{\DevLhsClosure}{68.18\%}

\newcommand{\VOneSpectraClosure}{92.38\%}

\newcommand{\VOneDirectClosure}{83.17\%}

\newcommand{\EFourCases}{166}

\newcommand{\EFourRuleTopThree}{60.84\%}

\newcommand{\EFourRawTopThree}{90.36\%}
\newcommand{\EFourSpectraTopOne}{77.11\%}
\newcommand{\EFourSpectraTopThree}{91.57\%}

\newcommand{\NFailDesigns}{590}
\newcommand{\MedianFailingConds}{20}
\newcommand{\TopFailCond}{\ensuremath{\mathrm{FF}/125^\circ\mathrm{C}/1.98\,\mathrm{V}}}
\newcommand{\TopFailCondPct}{77.29\%}
\newcommand{\SuiteSpearman}{0.6391}

\newcommand{\SuiteSpearmanP}{0.0466}

\newcommand{\UsdHeldOut}{958.97}

\newcommand{\UsdAll}{1172.00}

\newcommand{\SpectraClosedIntentPct}{87.04\%}
\newcommand{\SpectraClosedAfterPolishPct}{12.04\%}
\newcommand{\SpectraEditAcceptPct}{38.64\%}
\newcommand{\SpectraRawFallbackPct}{0.56\%}
\newcommand{\NHeldDominated}{9}
\newcommand{\NHeldNearVOne}{5}
\newcommand{\NHeldDegenerate}{4}
\newcommand{\NHeldFlagged}{13}

\ExplSyntaxOn
\tl_new:N \l__spectra_num_tl
\cs_new_protected:Npn \__spectra_num_use:
  {
    \regex_replace_all:nnN { ([0-9.]+) e \- 0* ([0-9]+) }
      { \cM\$ \1 \c{times} 10 \cU\^ \cB\{ - \2 \cE\} \cM\$ } \l__spectra_num_tl
    \regex_replace_all:nnN { (\A|[\[\(\s,]) [\-\+] (0\.0+) (\D|\Z) } { \1 \2 \3 } \l__spectra_num_tl
    \regex_replace_all:nnN { (\A|[\[\(\s,]) ([\-\+]) ([0-9]) } { \1 \cM\$ \2 \cM\$ \3 } \l__spectra_num_tl
    \tl_use:N \l__spectra_num_tl
  }
\NewDocumentCommand{\nm}{m}{
  \tl_set:No \l__spectra_num_tl {#1}
  \__spectra_num_use:
}
\NewDocumentCommand{\nmneg}{m}{
  \tl_set:No \l__spectra_num_tl {#1}
  \regex_replace_all:nnN { (\A|[\[\(\s,]) \- ([0-9]) } { \1 Q \2 } \l__spectra_num_tl
  \regex_replace_all:nnN { (\A|[\[\(\s,]) \+ ([0-9]) } { \1 \- \2 } \l__spectra_num_tl
  \regex_replace_all:nnN { Q } { \+ } \l__spectra_num_tl
  \regex_replace_once:nnN { \A \[ ([^,]*) , \s* ([^\]]*) \] \Z } { \[ \2 , \  \1 \] } \l__spectra_num_tl
  \__spectra_num_use:
}
\NewDocumentCommand{\nmabs}{m}{
  \tl_set:No \l__spectra_num_tl {#1}
  \regex_replace_all:nnN { (\A|[\[\(\s,]) [\-\+] ([0-9]) } { \1 \2 } \l__spectra_num_tl
  \__spectra_num_use:
}
\NewDocumentCommand{\np}{m}{
  \tl_set:No \l__spectra_num_tl {#1}
  \tl_remove_all:Nn \l__spectra_num_tl { \% }
  \tl_use:N \l__spectra_num_tl
}
\ExplSyntaxOff

\newcommand{\sys}{\textup{\textsc{SPECTRA}}\xspace}
\newcommand{\bench}{\textup{\textsc{SPECTRA-Bench}}\xspace}
\newcommand{\benchH}{\textup{\textsc{SPECTRA-Bench-H}}\xspace}

\icmltitlerunning{SPECTRA: Symbolic Program Execution and Corner-Targeted Robust Analog Optimization}

\begin{document}

\twocolumn[
\icmltitle{SPECTRA: Symbolic Program Execution and\texorpdfstring{\\}{ }Corner-Targeted Robust Analog Optimization}

\begin{icmlauthorlist}
\icmlauthor{Weiping Yan}{umncse,umnece}
\end{icmlauthorlist}
\icmlaffiliation{umncse}{Department of Computer Science and Engineering, University of Minnesota, Minneapolis, MN, USA}
\icmlaffiliation{umnece}{Department of Electrical and Computer Engineering, University of Minnesota, Minneapolis, MN, USA}
\icmlcorrespondingauthor{Weiping Yan}{yan00944@umn.edu}
\icmlkeywords{language-model agents, bilevel program synthesis, robust optimization, lazy constraint generation, analog circuit sizing}
\vskip 0.3in
]

\printAffiliationsAndNotice{}

\begin{abstract}
Synthesizing robust transistor-level analog circuits requires meeting coupled nonlinear specifications across all \NPVT{} process, voltage, and temperature (PVT) corners under costly per-corner SPICE evaluations.
Existing language-model agents and black-box sizers perturb raw device widths and lengths independently—breaking matching and saturation invariants—while either screening fixed corner subsets that miss circuit-specific worst cases or sweeping the full grid and exhausting simulation budgets.
We present \sys (\textbf{S}ymbolic \textbf{P}rogram \textbf{E}xecution and \textbf{C}orner-\textbf{T}argeted \textbf{R}obust \textbf{A}nalog Optimization), a training-free three-stage bilevel framework pairing executable physical design programs with lazy scenario generation.
The language model synthesizes a compact $g_m/I_D$ program inverted via BSIM4 lookup tables, four-channel SPICE operating-point and sensitivity diagnosis arbitrates between symbolic program edits and trust-region search, and Lazy Corner Exchange optimizes over a compact active corner set while verifying candidates in forecast-ordered early-exit batches.
Across \NHeld{} held-out SKY130 tasks spanning \NHeldFamilies{} circuit families (\NHeldRobust{} \NPVT{}-PVT robust, \NHeldNominal{} nominal), \sys attains \NatSpectraClosure{} overall closure (\NatSpectraTtsuccess{} nominal pass, \NatSpectraPvtsuccess{} \NPVT{}-PVT sign-off), significantly outperforming every baseline except ADO-LLM-style ($p_{\mathrm{Holm}} \le \NatArtisanP{}$). Lazy Corner Exchange lifts external optimizers by up to $\ProtoGlovaDelta{}$ PVT percentage points, four-channel diagnosis localizes \EFourSpectraTopThree{} of injected faults within Top-3, and Claude Opus~5.5 reaches \BbFtOpusSpectraClosure{} fixed-topology and \BbEteOpusSpectraClosure{} end-to-end closure.

\end{abstract}

\section{INTRODUCTION}
\label{sec:intro}

\begin{figure}[!t]
\centering
\includegraphics[width=0.82\columnwidth]{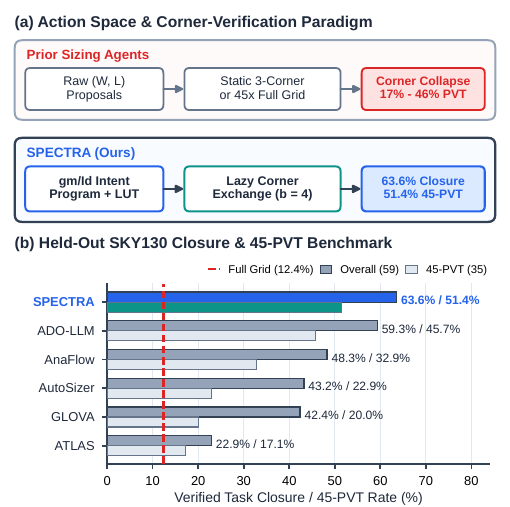}
\caption{Comparison between raw-geometry static-corner sizing agents and \sys. Combining executable $g_m/I_D$ design-intent programs with Lazy Corner Exchange attains \NatSpectraClosure{} held-out closure and \NatSpectraPvtsuccess{} \NPVT{}-corner PVT sign-off within \BudgetSims{} condition units, where one condition unit evaluates a circuit's full family SPICE testbench suite at a single PVT corner.}
\label{fig:teaser}
\end{figure}

Simulator-in-the-loop optimization is a central testbed for autonomous scientific and engineering agents: an agent proposes a design, a physics simulator evaluates coupled constraints, and iterative feedback drives revision.\footnote{Open-source repository containing the \sys source code, clean-room baseline adapters, optimal configurations, certified \bench and \benchH SKY130 suites, AnalogGym transfer tasks, Croissant~1.0 metadata, standalone CPU evaluation verifier (\texttt{verify\_artifact.py}), and companion technical report (\texttt{SPECTRA\_Technical\_Report.pdf}) with complete formal proofs: \url{https://github.com/appleweiping/SPECTRA}.} Analog and mixed-signal integrated circuit synthesis exposes the sharpest regime of this problem~\cite{razavi2017design,allen2012cmos}. Closing an operational amplifier or voltage regulator in the open 130\,nm SkyWater SKY130 process requires simultaneously meeting ten or more nonlinear DC, AC, transient, and noise specifications across all \NPVT{} combinations of five process corners $\mathrm{TT}$, $\mathrm{FF}$, $\mathrm{SS}$, $\mathrm{SF}$, and $\mathrm{FS}$, three temperatures $-40$, $27$, and $125^\circ\mathrm{C}$, and three supply rails $1.62$, $1.80$, and $1.98\,\mathrm{V}$ under a strict budget of \BudgetCalls{} LLM calls and \BudgetSims{} condition units, defined as one full family SPICE testbench-suite evaluation at a single PVT corner.

Recent advances approach transistor-level automation from two directions. Program-synthesis and bilevel language-model optimizers evolve symbolic scoring rules or fit numerical constants over thousands of inexpensive evaluations~\cite{romera2024funsearch,shojaee2025llmsr,ma2024bilevel,novikov2025alphaevolve}, while domain-specific analog agents either prompt language models to edit netlists directly~\cite{lai2025analogcoder,lai2026analogcoderpro,shi2025amsnetkg} or steer Bayesian and evolutionary search over raw device dimensions~\cite{yin2024adollm,chen2024artisan,kim2025glova,ahmadzadeh2025anaflow,yu2026autosizer,oh2026atlas}. Variation-aware sizing methods employ cutting-set worst-case loops~\cite{antreich1991worstcase,mutapcic2009cutting}, Gaussian-process robustness surrogates~\cite{bogunovic2018adversarially,tu2025rsizing}, or offline reinforcement-learning policies trained across tens of thousands of simulations~\cite{shi2022robustanalog,kong2024pvtsizing,kim2025ppaas,long2026analogscout}.

Training-free multi-corner closure under a strict simulation budget faces three coupled bottlenecks: (1)~\emph{Unstructured raw action spaces}: perturbing individual widths and lengths in $\mathcal{W}$ breaks current-mirror ratios, differential symmetry, and RC compensation tracking that human designers preserve by sizing in inversion-level $g_m/I_D$ coordinates~\cite{jespers2017gmid}; (2)~\emph{Intractable vs.\ miscalibrated corner checking}: evaluating all \NPVT{} corners per candidate leaves fewer than seven candidates in a \BudgetSims{}-unit budget, whereas static practitioner subsets miss circuit-dependent binding corners—across an optimizer-agnostic diagnostic cohort of \NFailDesigns{} nominal-passing SKY130 designs spanning all ten evaluated classical and LLM sizing methods over \NHeldFamilies{} circuit families, hot high-supply corner \TopFailCond{} fails in \TopFailCondPct{} of cases while a median of \MedianFailingConds{} non-TT corners fail simultaneously, exposing a headroom-and-power collapse law that overturns conventional low-supply priors; and (3)~\emph{Opaque scalar feedback}: returning scalar violations or pass/fail tables conceals whether failure stems from triode collapse, analytical equation error, or local parameter drift across corners.

To address these challenges, we propose \sys (shown in Figure~\ref{fig:teaser} and Figure~\ref{fig:framework}), a training-free bilevel optimization framework structured into three coupled closed-loop stages. Stage~1 (Symbolic $g_m/I_D$ Intent Compilation) prompts the language model for an executable Python design-intent program over compact physical quantities—$g_m/I_D$, channel lengths, branch currents, and compensation ratios—inverted into SKY130 geometry via 30 BSIM4 corner lookup tables and zero-simulation static electrical-rule checking. Stage~2 (Four-Channel Diagnosis and Bilevel Repair) optimizes candidates inside this physical manifold over a compact active corner set while extracting deterministic shortfall, $V_{\mathrm{dsat}}$/OP headroom, analytical-mismatch, and sensitivity channels to arbitrate between rewriting the program (\textsc{Edit}) and updating its parameter box (\textsc{Refine}). Stage~3 (Lazy Corner Exchange and \NPVT{}-PVT Sign-Off) treats the \NPVT{}-corner grid as constraints generated on demand by a charged, batch early-exit separation oracle.

Our main contributions are summarized as follows:
\begin{itemize}[leftmargin=*,topsep=1.5pt,itemsep=1.5pt]
\item \textbf{Empirical diagnosis of budgeted multi-corner SKY130 sizing.} Across \NFailDesigns{} nominal-passing designs spanning ten classical and LLM sizing methods over \NHeldFamilies{} BSIM4 circuit families, we diagnose raw-geometry invariant collapse, opaque scalar SPICE feedback, and hot high-supply corner dominance, with \TopFailCond{} binding in \TopFailCondPct{} of designs alongside a median of \MedianFailingConds{} simultaneous non-TT corner violations.
\item \textbf{Three-stage bilevel $g_m/I_D$ program lifting and Lazy Corner Exchange with theoretical bounds.} We propose \sys, combining executable BSIM4 $g_m/I_D$ design-intent programs, zero-call four-channel causal SPICE diagnosis for hierarchical \textsc{Edit}/\textsc{Refine} repair, and forecast-ordered batch early-exit corner exchange supported by formal rejection-cost and termination guarantees in \cref{prop:cost,prop:term}.
\item \textbf{Held-out multi-corner verification, fault localization, and cross-optimizer protocol transfer.} Across \NHeld{} certified held-out SKY130 tasks split into \NHeldRobust{} \NPVT{}-corner PVT robust tasks and \NHeldNominal{} nominal tasks, \sys attains the highest overall closure at \NatSpectraClosure{}, nominal typical-corner pass rate at \NatSpectraTtsuccess{}, and \NPVT{}-corner PVT sign-off at \NatSpectraPvtsuccess{}, together with the lowest mean normalized worst-corner constraint-shortfall sum at \NatSpectraPVTViol{}, statistically outperforming every baseline except ADO-LLM-style under Holm-adjusted Wilcoxon testing while delivering up to $\ProtoGlovaDelta{}$ percentage points of PVT lift when transplanted into external optimizers, localizing \EFourSpectraTopThree{} of \EFourCases{} injected faults within Top-3, and transferring zero-shot to \NGymTopologies{} third-party AnalogGym amplifier topologies.
\end{itemize}

\section{RELATED WORK}
\label{sec:related}

\textbf{Scenario generation and adaptive evaluation capping.} Classical exchange and cutting-plane algorithms solve semi-infinite and minimax programs by iteratively appending violated scenarios returned by a pessimizing oracle~\cite{blankenship1976infinitely,hettich1993semi,mutapcic2009cutting}, whereas adversarially robust Bayesian optimization models worst-case objectives via Gaussian-process surrogates~\cite{bogunovic2018adversarially,tu2025rsizing}. Algorithm configuration methods such as ParamILS adaptive capping~\cite{hutter2009paramils}, irace~\cite{lopez2016irace}, and Hyperband~\cite{li2018hyperband} terminate poor candidates early across fixed instance distributions. Classical cutting-set loops assume uncharged inner maximizers or consume full scenario sweeps per iteration, while adaptive racing caps fixed instance pools without dynamically constructing an active constraint set under per-condition simulation charges. \sys's Lazy Corner Exchange (\cref{sec:cx}) unifies active-set constraint growth with a forecast-ordered batch early-exit separation oracle (\cref{prop:cost,prop:term}), cutting mean rejection cost from 44 simulations to \CxPriorFirstFail{} and outperforming static, TT-gated, and full-grid protocols across \cref{tab:cx,tab:proto}.

\textbf{Language-model program search and analog sizing.} Language models have been deployed as black-box proposal distributions~\cite{yang2024opro}, evolutionary program mutators over thousands of evaluations~\cite{romera2024funsearch,novikov2025alphaevolve}, and bilevel hypothesis generators paired with inner numerical fitting~\cite{shojaee2025llmsr,ma2024bilevel}. In analog design automation, netlist-coding agents generate SPICE decks directly from simulator feedback~\cite{lai2025analogcoder,lai2026analogcoderpro,bao2026analogagent,shi2025amsnetkg}, whereas fixed-topology sizing frameworks steer Gaussian-process, evolutionary CMA-ES~\cite{hansen2016cma}, multivariate TPE~\cite{bergstra2011tpe,akiba2019optuna}, or regional search over raw device widths and lengths~\cite{yin2024adollm,chen2024artisan,kim2025glova,ahmadzadeh2025anaflow,yu2026autosizer,oh2026atlas}; recent works also inject $g_m/I_D$ tables into prompts~\cite{chen2025whitebox,park2026craft,ghosh2026nemesis2,bujana2026selfcalibrating} or pre-train variation-aware RL policies offline~\cite{shi2022robustanalog,kong2024pvtsizing,kim2025ppaas,tang2026rasnil,long2026analogscout}. Raw-$(W,L)$ search and one-shot prompt helpers break coupled matching and saturation invariants during numerical optimization and rely on opaque scalar losses that obscure device-level root causes. \sys instead compiles the model-written $g_m/I_D$ program into a re-executable bilevel optimization manifold paired with deterministic four-channel SPICE diagnosis (\cref{sec:intent}), attaining the highest held-out closure and lowest worst-corner constraint shortfall across all \NHeldFamilies{} SKY130 circuit families (\cref{tab:main}).

\section{THE \sys FRAMEWORK}
\label{sec:method}

\begin{figure*}[t]
\centering
\includegraphics[width=\textwidth]{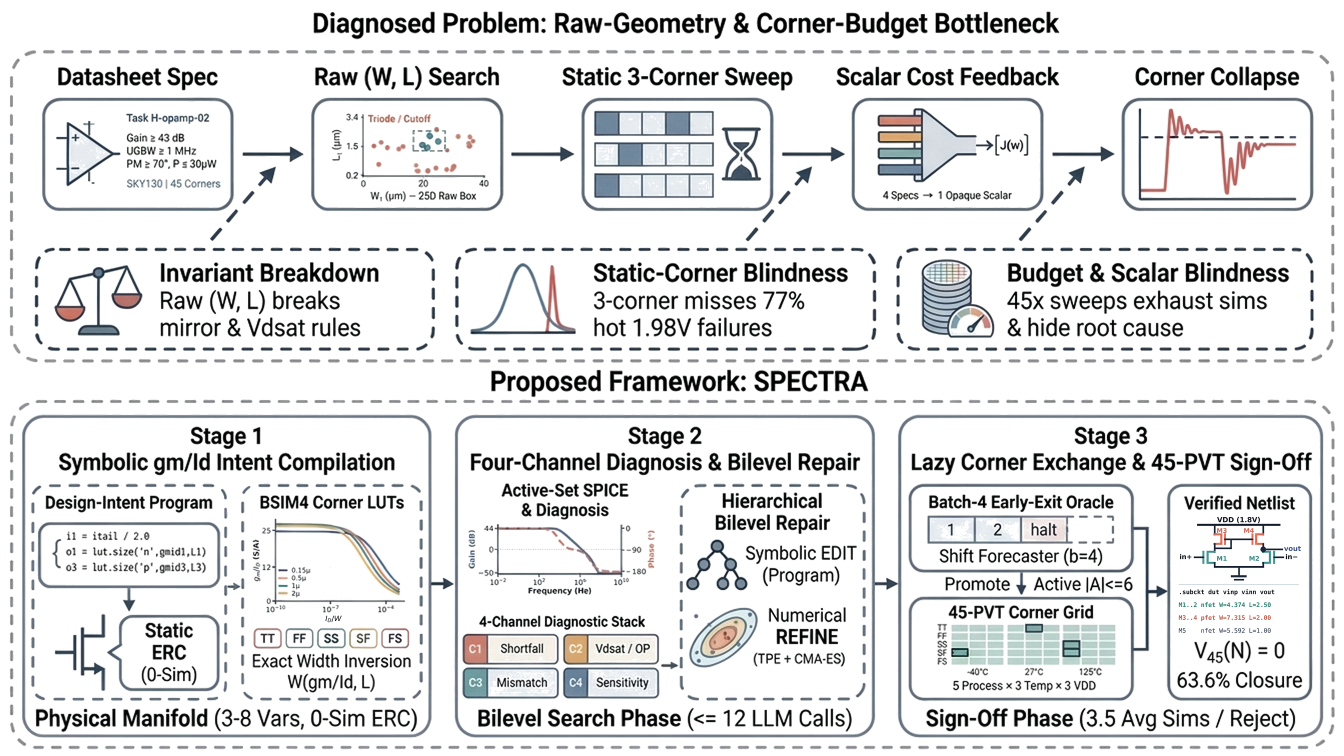}
\caption{Diagnosed bottlenecks and three-stage architecture of \sys. \emph{Top:} raw $(W,L)$ search and static/full-grid sweeps break invariants, miss hot $1.98\,\mathrm{V}$ failures, and exhaust tight budgets. \emph{Bottom:} Stage~1 compiles symbolic $g_m/I_D$ programs through BSIM4 corner LUTs and static ERC; Stage~2 pairs active-set SPICE with four-channel \texttt{C1}--\texttt{C4} diagnosis and bilevel \textsc{Edit}/\textsc{Refine} repair; Stage~3 signs off all \NPVT{} corners ($V_{45}(N)=0$) via batch early-exit Lazy Corner Exchange.}
\label{fig:framework}
\end{figure*}

\subsection{Bilevel Problem Formulation}
\label{sec:problem}
\textbf{Constrained multi-scenario synthesis.} A synthesis task specifies a natural-language datasheet description, port interface, testbench loads, quantitative constraints $\mathcal{S}=\{(s,\circ_s,\tau_s)\}$ with $\circ_s\in\{\ge,\le,\text{range}\}$, and a finite scenario set $\mathcal{C}$: either the nominal corner $c_{\mathrm{TT}}$ ($\mathrm{TT}, 27^\circ\mathrm{C}, 1.80\,\mathrm{V}$) or the \NPVT{}-corner PVT grid $\{\mathrm{TT,FF,SS,SF,FS}\}\times\{-40,27,125^\circ\mathrm{C}\}\times\{1.62,1.80,1.98\,\mathrm{V}\}$. On fixed topologies, the task supplies a parametric netlist $N(\mathbf{w})$ over $D$ raw geometry variables $\mathbf{w}\in\mathcal{W}\subset\mathbb{R}^D$. Evaluating a candidate netlist $N$ across its testbench suite at a single condition $c\in\mathcal{C}$ yields measurements $m_{s,c}(N)$ at a cost of one condition unit under hard budgets $B_{\mathrm{sim}}$ and $B_{\mathrm{LLM}}$. Defining the normalized constraint shortfall $v_s(m)\in[0,v_{\max}]$ (decade gap $\log_{10}(\tau_s/m)$ for scale metrics, relative gap to $|\tau_s|$ for linear/dB metrics, and window-normalized distance for range targets), the worst-case violation over any subset $C\subseteq\mathcal{C}$ is
\begin{equation}
V_{C}(N)=\max_{c\in C}\;\sum_{s\in\mathcal{S}} v_s\big(m_{s,c}(N)\big),
\label{eq:goal}
\end{equation}
so multi-corner sign-off holds iff $V_{45}(N)\equiv V_{\mathcal{C}}(N)=0$ for $|\mathcal{C}|=\NPVT{}$ in \cref{eq:goal} under independent out-of-loop verification (matching Stage~3 of \cref{fig:framework}).

\textbf{Stage 1: Symbolic $g_m/I_D$ intent compilation.} Rather than perturbing high-dimensional raw coordinates $\mathbf{w}\in\mathcal{W}$ directly, \sys synthesizes an executable Python program $P=(\Theta_P,f_P)$ defining a compact physical intent box $\Theta_P\subset\mathbb{R}^d$ ($d\ll D$) and deterministic lifting transformation
\begin{equation}
f_P:\ \theta\in\Theta_P\ \longmapsto\ \big(N_\theta,\ \hat m(\theta)\big),
\label{eq:program}
\end{equation}
which maps physical inversion levels, channel lengths, and branch currents into SKY130 device dimensions via 30 BSIM4 corner-temperature $g_m/I_D$ lookup tables while emitting analytical performance predictions $\hat m(\theta)$. Writing $V_C(\theta)\coloneqq V_C(N_\theta)$, outer language-model steps revise the functional lifting map in \cref{eq:program}, whereas inner numerical steps optimize $\theta\in\Theta_P$ at zero LLM cost, preserving differential symmetry, mirror ratios, and pole-zero tracking across every candidate.

\subsection{Stage 3: Lazy Corner Exchange and Sign-Off}
\label{sec:cx}
Directly minimizing $V_{\mathcal{C}}(\theta)$ in \cref{eq:goal} by evaluating all $|\mathcal{C}|=\NPVT{}$ corners per candidate inflates inner-loop cost by $|\mathcal{C}|\times$. Lazy Corner Exchange reformulates $\min_{\theta\in\Theta_P} V_{\mathcal{C}}(\theta)$ as lazy constraint generation over $\mathcal{C}$ driven by a charged, batch early-exit separation oracle (\cref{alg:spectra}). It maintains a compact active corner set $A\subseteq\mathcal{C}$ initialized to $\{c_{\mathrm{TT}}\}$ with bounded capacity $|A|\le K_{\max}$, restricting inner-loop SPICE evaluations to $A$.

\begin{algorithm}[t]
\caption{One \sys run, fixed-topology track (settings in \cref{tab:app-hparams})}
\label{alg:spectra}
\small
\begin{algorithmic}[1]
\STATE $P\leftarrow$ model(specification, template, cards); $A\leftarrow\{c_{\mathrm{TT}}\}$
\WHILE{condition units remain}
  \STATE run a tranche of TPE or trust-region CMA-ES on $J_A$ (\cref{eq:restricted}) over $\Theta_P$ ($\mathcal{W}$ after raw-polish switch); refit \cref{eq:shift} online
  \IF{a candidate $\theta$ satisfies $V_A(\theta)=0$}
    \STATE simulate $\mathcal{C}\setminus A$ in decreasing $\hat V_c(\theta)$, $b$ corners per batch, halting at the first failing batch
    \STATE \textbf{if} no batch failed \textbf{then return} $N_\theta$ ($V_{45}(N_\theta)=0$)
    \STATE promote violated corners into $A$; evict lowest-forecast non-TT members if $|A|>K_{\max}$
  \ENDIF
  \STATE \textbf{if} two tranches stall without improvement \textbf{or} $< B_{\mathrm{sim}}/4$ units remain \textbf{then} switch once to local raw box $\mathcal{W}$ around lifted incumbent
  \STATE $a\leftarrow$ model($P$, channels C1--C4 of incumbent, cards, trace); after switch, $a$ proposes raw coordinates
  \STATE \textbf{if} $a=$\,\textsc{Edit}$(P')$ and a bounded TPE trial of $P'$ beats the incumbent \textbf{then} $P\leftarrow P'$
  \STATE \textbf{if} $a=$\,\textsc{Refine} \textbf{then} update bounds or center of $\Theta_P$
\ENDWHILE
\STATE \textbf{return} best candidate (typical-corner pass first, then lowest violation)
\end{algorithmic}
\end{algorithm}

\textbf{Batch early-exit separation oracle.} Whenever an inner candidate satisfies all active constraints ($V_A(\theta)=0$), the separation oracle probes the unsimulated complement $\mathcal{C}\setminus A$ along a priority ordering $\pi$ in parallelizable batches of $b$ corners, halting immediately after the first batch containing any violated condition ($V_c(\theta)>0$). If every batch passes, global feasibility $V_{\mathcal{C}}(\theta)=0$ is certified and $N_\theta$ is returned; otherwise, all violated corners in the halting batch are promoted into $A$ (retaining $c_{\mathrm{TT}}$, the newly failed corners, and the highest-forecast members whenever $|A|>K_{\max}$).

\begin{proposition}[Bounded rejection cost]
\label{prop:cost}
Let a candidate violate a nonempty subset $F\subseteq\mathcal{C}\setminus A$ among $n=|\mathcal{C}\setminus A|$ unsimulated conditions, and let $r_\pi=\min_{c\in F}\mathrm{rank}_\pi(c)$. The oracle simulates at most $\min\{n,\,b\lceil r_\pi/b\rceil\}\le r_\pi+b-1$ conditions to reject the candidate and exactly $n$ to certify a feasible one. Under a uniformly random order $\pi$, $\mathbb{E}[r_\pi]=(n+1)/(|F|+1)$.
\end{proposition}

\begin{proposition}[Exact finite-grid termination]
\label{prop:term}
With uncapped $A$, guard weight $\lambda=0$, and an exact inner solver returning $\theta\in\Theta_P$ with $V_A(\theta)=0$ whenever one exists, Lazy Corner Exchange either returns a globally feasible design $V_{\mathcal{C}}(\theta)=0$ or certifies infeasibility over $\Theta_P$ in at most $|\mathcal{C}|-1$ oracle rejections.
\end{proposition}

Proofs are given in \cref{app:proofs}. Because nominal-passing designs that fail sign-off typically violate many non-TT conditions simultaneously (median $|F|=\MedianFailingConds{}$), \cref{prop:cost} yields an order-of-magnitude reduction in rejection cost even prior to surrogate convergence.

\textbf{Online corner-shift model and restricted objective.} Let $g_s$ denote the scale transform in which shortfall $v_s$ is linear ($\log_{10}$ for scale metrics; linear otherwise). For condition $c$ with process $p(c)$, temperature $t(c)$, and supply $u(c)$, \sys fits an online main-effects ridge regression ($\lambda_r=0.3$) across all non-TT simulations observed within the run:
\begin{equation}
g_s(m_{s,c})-g_s(m_{s,c_{\mathrm{TT}}})=\alpha_{s,p(c)}+\beta_{s,t(c)}+\gamma_{s,u(c)}+\varepsilon.
\label{eq:shift}
\end{equation}
From a candidate's $c_{\mathrm{TT}}$ measurements, \cref{eq:shift} produces violation forecasts $\hat V_c(\theta)$ for all $c\notin A$ (defaulting to a domain-risk prior before non-TT data accumulate) to order oracle batches and form the guarded restricted objective
\begin{equation}
J_A(\theta)=\max\Big\{V_A(\theta),\ \lambda\max_{c\notin A}\hat V_c(\theta)\Big\},
\label{eq:restricted}
\end{equation}
with guard weight $\lambda\in(0,1)$, augmented far from feasibility by a smooth logarithmic tail over uncapped shortfalls (\cref{app:impl}) so search gradients never vanish.

\subsection{Stage 2: Four-Channel Diagnosis and Bilevel Repair}
\label{sec:intent}
\label{sec:lut}
\label{sec:eval}
\label{sec:diag}
\label{sec:repair}
\textbf{BSIM4 LUT sizing and static ERC.} Each program $P$ declares bounded physical parameters \texttt{PARAMS} (automatically log-scaled across wide dynamic ranges) and implements \cref{eq:program} via \texttt{lift(p, lut, spec)} on fixed topologies or \texttt{design(p, lut, spec)} end to end. Calling \texttt{lut.size(dev, gm\_id, L, Id, vds, vsb)} interpolates SKY130 BSIM4 corner-temperature tables, inverts $g_m/I_D(V_{GS})$ on the strong-inversion branch, and scales device width $W=W_{\mathrm{ref}}I_D/I_{D,\mathrm{ref}}(V_{GS}^\star)$ while returning $(V_{GS}, V_{th}, V_{\mathrm{dsat}}, g_m, g_{ds}, f_T)$ and terminal capacitances. Programs run in an AST-checked sandbox, and static electrical-rule checking (ERC) rejects floating nets, missing DC paths, and illegal bulk ties prior to SPICE simulation.

\textbf{Four-channel diagnostic stack.} Following each search tranche on $J_A(\theta)$ in \cref{eq:restricted}, a deterministic analyzer extracts the four zero-call diagnostic channels depicted in Stage~2 of \cref{fig:framework}:
(C1)~\emph{Shortfall}, tabulating targets, simulated metrics $m_{s,c}$, analytical predictions $\hat m_s$, and shortfalls $v_s$ across $c\in A$;
(C2)~\emph{$V_{\mathrm{dsat}}$ / OP}, classifying every MOSFET into saturation, edge-of-saturation ($V_{DS}-V_{\mathrm{dsat}}<\Delta V_{\mathrm{head}}$), triode, subthreshold, or cutoff alongside $g_m/I_D$ and intrinsic gain $g_m/g_{ds}$, linked to violated constraints via 17 topology-aware rules;
(C3)~\emph{Mismatch}, flagging metrics where relative prediction discrepancy $|\hat m_s - m_s|/|m_s|$ exceeds $\tau_{\mathrm{err}}$ to isolate flawed equations inside $f_P$; and
(C4)~\emph{Sensitivity}, computing least-squares slopes of $J_A(\theta)$ across archived intent evaluations (or local finite differences end to end).

\textbf{Hierarchical repair and bilevel complexity.} Conditioned on channels (C1)--(C4) and family knowledge cards, the language model arbitrates between \textsc{Refine} (re-centering or rescaling $\Theta_P$ when equations hold) and \textsc{Edit} (synthesizing a corrected program $P'$, accepted on fixed topologies iff a bounded TPE trial improves upon the incumbent). Inner tranches alternate global multivariate TPE~\cite{bergstra2011tpe,akiba2019optuna} with adaptive trust-region CMA-ES~\cite{hansen2016cma} initialized at radius $r_0$ (expanding by $\gamma_{\mathrm{exp}}>1$ on progress and contracting by $\gamma_{\mathrm{con}}<1$ on stalls), followed upon late-budget plateau by a local raw-box polish around the lifted incumbent (\cref{app:impl}). Together, program lifting and lazy exchange reduce per-iteration sample complexity from $O(D\,|\mathcal{C}|)$ raw full-grid evaluations to $O(d\,|A|)$ invariant-preserving evaluations with $d\ll D$ and $|A|\le K_{\max}\ll |\mathcal{C}|$.
\label{sec:budget}

\section{EXPERIMENTS}
\label{sec:exp}
\subsection{Experimental Setup}
\label{sec:setup}

\textbf{Benchmarks, backbones, and hyperparameters.} We evaluate on \benchH, a post-freeze suite of \NHeld{} SPICE-certified SKY130 tasks spanning \NHeldFamilies{} analog and mixed-signal families (amplifiers, op-amps, closed-loop op-amp applications, TIAs, current mirrors, LDOs, voltage references, comparators, StrongARM latches, Schmitt triggers, ring VCOs, and active filters) generated strictly after freezing \sys (\cref{app:datasheet}). Every task carries a withheld reference design certifying simultaneous feasibility across all \NPVT{} PVT corners (\NHeldRobust{} robust tasks) or at nominal $c_{\mathrm{TT}}$ (\NHeldNominal{} tier-3 nominal tasks defined by $1\,\mathrm{dB}$ gain, $2^\circ$ phase-margin, and $5\%$ bandwidth/power margins relative to Pareto witnesses). Each run operates under locked caps of $B_{\mathrm{LLM}}=\BudgetCalls{}$ LLM calls and $B_{\mathrm{sim}}=\BudgetSims{}$ condition units (\BudgetSimsRobustEte{} on robust end-to-end tasks). Claude Sonnet~5.5 serves as the default code-reasoning backbone, complemented by Claude Haiku~5.5 and Claude Opus~5.5 in cross-tier scaling studies (\cref{sec:e2e}) and zero-shot transfer across \NGymTasks{} tasks on \NGymTopologies{} third-party AnalogGym three-stage amplifier topologies~\cite{li2024analoggym,li2026analoggymopt}. All \sys hyperparameters were locked on disjoint pre-freeze development tasks: $K_{\max}=6$, $b=4$, $\lambda_r=0.3$, $\lambda=0.7$, $\tau_{\mathrm{err}}=0.25$, $r_0=0.32$, $\gamma_{\mathrm{exp}}=1.25$, and $\gamma_{\mathrm{con}}=0.70$, as detailed in \cref{tab:app-hparams} of \cref{app:impl}.

\textbf{Baselines, fairness boundaries, and statistical protocol.} On fixed topologies, we benchmark \sys against nine baselines: seven clean-room framework reproductions denoted ``-style''—AnalogCoder-style~\cite{lai2025analogcoder}, ADO-LLM-style~\cite{yin2024adollm}, AnaFlow-style~\cite{ahmadzadeh2025anaflow}, Artisan-style~\cite{chen2024artisan}, AutoSizer-style~\cite{yu2026autosizer}, ATLAS-style~\cite{oh2026atlas}, and GLOVA-style~\cite{kim2025glova}—plus multivariate TPE~\cite{bergstra2011tpe,akiba2019optuna} and restarted CMA-ES~\cite{hansen2016cma}, alongside a uniform random-search floor (\FixFloorRandomClosure{}). All ``-style'' clean-room baseline adapters share identical natural-language specifications, parametric netlist builders, variable bounds, SKY130 device summaries, family knowledge cards, \texttt{ngspice}-42~\cite{ngspice42} BSIM4~\cite{sky130pdk} condition-unit accounting, out-of-loop \NPVT{}-corner verification, and validated published control-flow hyperparameters (\cref{app:baselines}). Offline multi-thousand-episode reinforcement-learning pre-training (GLOVA policy networks) and schematic-image inputs (AnalogCoder-Pro vision prompts) fall outside the training-free text-only per-task budget and are adapted via their published training-free text search loops under the locked test-time budget. We evaluate both native Static 3-Corner baseline screening (\cref{tab:main}) and cross-optimizer transplantation of Lazy Corner Exchange (\cref{tab:proto}; full shared-exchange matrix in \cref{app:shared}) using exact two-sided Wilcoxon signed-rank tests with Holm step-down multiplicity adjustment ($p_{\mathrm{Holm}}<0.05$) and 95\% template-clustered bootstrap confidence intervals (\cref{app:repro}).

\subsection{Main Comparison Under Native Protocols}
\label{sec:main}

\begin{table*}[t]
\caption{Fixed-topology comparison on \benchH (\NHeld{} SKY130 tasks: \NHeldRobust{} \NPVT{}-PVT robust, \NHeldNominal{} nominal; matched native protocols, 1,180 cells). Bold marks best and underline marks runner-up in each quality column; W, T, L list task wins, ties, and losses of \sys.}
\label{tab:main}
\centering
\footnotesize\setlength{\tabcolsep}{3.3pt}
\begin{tabular}{lrrrrrrrrrrrr}
\toprule
Method & Closure (\%) & 95\% CI & TT (\%) & PVT (\%) & Viol. & Units & Calls & W & T & L & $p_\mathrm{Holm}$ & $p^\mathrm{PVT}_\mathrm{Holm}$ \\
\midrule
\sys (ours) & \textbf{63.56} & [50.91, 77.91] & \textbf{92.37} & \textbf{51.43} & \textbf{0.2326} & 193.42 & 3.69 & -- & -- & -- & -- & -- \\
\midrule
AnalogCoder-style & 33.90 & [21.00, 48.94] & 62.71 & 32.86 & 0.6248 & 38.67 & 9.81 & 28 & 27 & 4 & 0.0001 & 0.1113 \\
ADO-LLM-style & \underline{59.32} & [48.66, 70.69] & \underline{90.68} & \underline{45.71} & 0.4575 & 190.25 & 4.58 & 11 & 41 & 7 & 0.5157 & 0.5557 \\
AnaFlow-style & 48.31 & [35.94, 61.54] & 86.44 & 32.86 & 0.5751 & 211.31 & 3.48 & 18 & 36 & 5 & 0.0096 & 0.0701 \\
Artisan-style & 47.46 & [33.61, 59.84] & 75.42 & 34.29 & \underline{0.3948} & 218.71 & 1.42 & 19 & 32 & 8 & 0.0198 & 0.1113 \\
AutoSizer-style & 43.22 & [34.42, 53.57] & 87.29 & 22.86 & 0.6427 & 243.23 & 3.64 & 21 & 33 & 5 & 0.0021 & 0.0098 \\
ATLAS-style & 22.88 & [10.48, 36.21] & 56.78 & 17.14 & 0.7147 & 268.42 & 0.00 & 31 & 26 & 2 & $<$0.0001 & 0.0030 \\
GLOVA-style & 42.37 & [31.45, 51.72] & 82.20 & 20.00 & 0.5674 & 216.83 & 1.00 & 21 & 33 & 5 & 0.0019 & 0.0034 \\
TPE & 35.59 & [22.73, 48.36] & 68.64 & 24.29 & 0.6631 & 241.96 & 0.00 & 23 & 31 & 5 & 0.0002 & 0.0158 \\
CMA-ES & 40.68 & [28.18, 51.54] & 70.34 & 22.86 & 0.6273 & 240.69 & 0.00 & 23 & 30 & 6 & 0.0052 & 0.0225 \\
\bottomrule
\end{tabular}

\end{table*}

\begin{figure*}[t]
\centering
\includegraphics[width=0.94\textwidth]{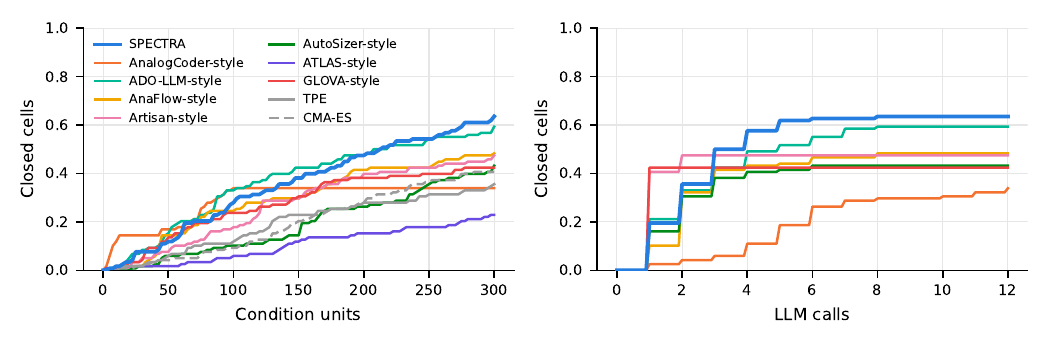}
\caption{Anytime closure trajectories on \benchH across condition units (left) and LLM calls (right) under native protocols. \sys leads sample efficiency across the entire \BudgetSims{}-unit horizon while averaging \NatSpectraCalls{} LLM calls per run.}
\label{fig:anytime-main}
\end{figure*}

\textbf{Mechanistic baseline regimes vs.\ \sys.} \Cref{tab:main} compares \sys against all nine baselines operating under their native corner-screening protocols across all \NHeld{} held-out tasks (\NHeldRobust{} \NPVT{}-corner PVT robust and \NHeldNominal{} nominal). External methods separate into three failure regimes:
(i)~optimizer-free netlist prompting (AnalogCoder-style, \NatAnalogCoderClosure{}) exhausts \NatAnalogCoderCalls{} LLM calls while evaluating only \NatAnalogCoderSims{} condition units without numerical local refinement;
(ii)~zero-call raw-$(W,L)$ optimizers (ATLAS-style, TPE, and CMA-ES, \NatAtlasClosure{}--\NatCmaesClosure{}) distort current-mirror ratios and $V_{\mathrm{dsat}}$ saturation headroom across 15--28 raw dimensions; and
(iii)~LLM-seeded raw-box searchers under Static 3-Corner screening (GLOVA-style, AutoSizer-style, Artisan-style, and AnaFlow-style, \NatGlovaClosure{}--\NatAnaFlowClosure{}) pass nominal $c_{\mathrm{TT}}$ frequently (\NatArtisanTtsuccess{}--\NatAutoSizerTtsuccess{}) yet collapse on unscreened hot $1.98\,\mathrm{V}$ corners (\NatGlovaPvtsuccess{}--\NatArtisanPvtsuccess{} PVT).
\sys attains the highest overall closure (\NatSpectraClosure{}, 95\% CI \NatSpectraClosureCI{}), nominal typical-corner pass rate (\NatSpectraTtsuccess{}), and \NPVT{}-corner PVT sign-off (\NatSpectraPvtsuccess{}), statistically outperforming every baseline except ADO-LLM-style under Holm-adjusted Wilcoxon testing ($p_{\mathrm{Holm}} \le \NatArtisanP{}$). Relative to runner-up ADO-LLM-style (\NatAdoLlmClosure{} overall, \NatAdoLlmPvtsuccess{} PVT, \NatAdoLlmTaskWins{} task wins, \NatAdoLlmTaskTies{} ties, and \NatAdoLlmTaskLosses{} losses), \sys nearly halves mean normalized worst-corner shortfall (\NatSpectraPVTViol{} vs.\ \NatAdoLlmPVTViol{}, and below Artisan-style's \NatArtisanPVTViol{}) at fewer LLM calls (\NatSpectraCalls{} vs.\ \NatAdoLlmCalls{}).

\begin{figure}[t]
\centering
\includegraphics[width=\columnwidth]{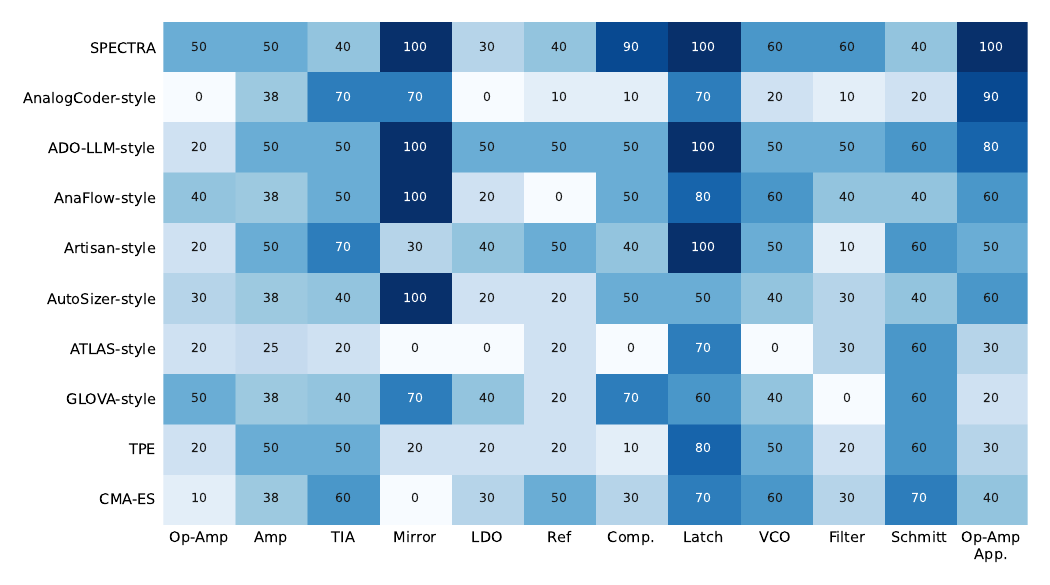}
\caption{Per-family closure (\%) across \NHeldFamilies{} SKY130 circuit classes under native protocols; \sys leads or ties on nine families.}
\label{fig:nat-families}
\end{figure}

\textbf{Sample efficiency and per-family manifold provenance.} In \cref{fig:anytime-main}, \sys establishes an early lead from 50 condition units onward through \BudgetSims{} units. Across closed fixed-topology runs, \SpectraClosedIntentPct{} converge directly inside the low-dimensional $g_m/I_D$ intent manifold before local raw polish (\SpectraClosedAfterPolishPct{} close during polish; \SpectraRawFallbackPct{} trigger raw fallback), while \SpectraEditAcceptPct{} of symbolic \textsc{Edit} trials improve upon the incumbent. Per-family results in \cref{fig:nat-families} (\cref{app:families}) show $100.00\%$ closure on current mirrors, StrongARM latches, and closed-loop op-amp applications and $90.00\%$ on comparators, where differential symmetry and branch-ratio invariants govern feasibility, whereas multi-loop LDOs ($30.00\%$) and references ($40.00\%$) expose the tightest stability-and-regulation trade-offs.

\subsection{Lazy Corner Exchange and Protocol Transfer}
\label{sec:cx-exp}
\label{sec:analysis}

\begin{table}[t]
\caption{Corner-protocol comparison around \sys on \NHeldRobust{} robust tasks (three runs). Bold marks best and underline runner-up.}
\label{tab:cx}
\centering
{\footnotesize\setlength{\tabcolsep}{3pt}\resizebox{\columnwidth}{!}{\begin{tabular}{lrrrrr}
\toprule
Protocol & PVT (\%) & Units & Units to close & $\Delta$ (pp) & $p_\mathrm{Holm}$ \\
\midrule
Lazy Corner Exchange & \textbf{51.43} & \textbf{227.30} & \textbf{146.50} & -- & -- \\
\midrule
Static 3-Corner & 25.71 & 263.92 & 160.00 & $-$25.71 & 0.0009 \\
Supply-Extreme 5-Corner & \underline{40.95} & \underline{247.94} & 185.00 & $-$10.48 & 0.0313 \\
TT-Gated Sweep & 23.81 & 264.90 & \underline{155.00} & $-$27.62 & 0.0004 \\
Full 45-Corner Grid & 12.38 & 256.71 & 225.00 & $-$39.05 & $<$0.0001 \\
\bottomrule
\end{tabular}
}}
\end{table}

\begin{table}[t]
\caption{Four-arm $2\times 2$ corner-exchange factorial on \NHeldRobust{} robust tasks (three runs, $\lambda=0$). Bold marks best and underline runner-up.}
\label{tab:factorial}
\centering
{\footnotesize\setlength{\tabcolsep}{3.4pt}\resizebox{\columnwidth}{!}{% generated by scripts/factorial_f.py (Addendum F)
\begin{tabular}{llrrrr}
\toprule
Promotion & Early Exit & PVT (\%) & Units & Units to close & $\Delta$ (pp) \\
\midrule
On & On & \textbf{50.48} & \textbf{223.01} & \textbf{118.00} & \textbf{+26.67} \\
On & Off & \underline{41.90} & 244.00 & 173.00 & \underline{+18.10} \\
Off & On & 37.14 & \underline{239.74} & \underline{125.00} & +13.33 \\
Off & Off & 23.81 & 264.90 & 155.00 & -- \\
\bottomrule
\end{tabular}
}}
\end{table}

\begin{table}[t]
\caption{Transplanting Lazy Corner Exchange across nine inner-loop searchers on \NHeldRobust{} robust tasks (two runs). Bold marks best and underline runner-up; W, T, L list task wins, ties, and losses.}
\label{tab:proto}
\centering
{\footnotesize\setlength{\tabcolsep}{2.6pt}\resizebox{\columnwidth}{!}{% generated by scripts/protocol_study.py (docs/EVALUATION_PROTOCOL.md)
\begin{tabular}{lrrrrrrr}
\toprule
Method & Static 3-Corner (\%) & Lazy Corner Exchange (\%) & $\Delta$ (pp) & W & T & L & $p_\mathrm{Holm}$ \\
\midrule
\sys (ours) & 28.57 & \underline{51.43} & \underline{+22.86} & 12 & 21 & 2 & 0.0361 \\
\midrule
ADO-LLM-style & \textbf{45.71} & 47.14 & +1.43 & 4 & 27 & 4 & 1.0000 \\
AnaFlow-style & 32.86 & 31.43 & $-$1.43 & 5 & 24 & 6 & 1.0000 \\
Artisan-style & \underline{34.29} & 34.29 & 0.00 & 6 & 23 & 6 & 1.0000 \\
AutoSizer-style & 22.86 & 32.86 & +10.00 & 9 & 22 & 4 & 0.8584 \\
ATLAS-style & 17.14 & 24.29 & +7.14 & 5 & 29 & 1 & 0.9375 \\
GLOVA-style & 20.00 & \textbf{52.86} & \textbf{+32.86} & 17 & 18 & 0 & 0.0001 \\
TPE & 24.29 & 37.14 & +12.86 & 9 & 24 & 2 & 0.3145 \\
CMA-ES & 22.86 & 31.43 & +8.57 & 8 & 24 & 3 & 1.0000 \\
\bottomrule
\end{tabular}
}}
\end{table}

\textbf{Budget-allocation physics and $2\times 2$ factorial.} \Cref{tab:cx} and \cref{tab:factorial} isolate how corner scheduling governs robust closure across all \NHeldRobust{} robust tasks. Full 45-Corner Grid (\PvtAblEPvtFullPvtsuccess{}, $p_{\mathrm{Holm}}$ \PvtAblEPvtFullP{}) exhausts \BudgetSims{} condition units within six candidate evaluations; TT-Gated Sweep (\PvtAblEPvtTTGatePvtsuccess{}, $p_{\mathrm{Holm}}=\PvtAblEPvtTTGateP{}$) spends \VerUnitsPvtArmPvtTTGate{} verification units per run sweeping all 44 non-TT corners on flawed nominal candidates without updating the active constraint set; and Static 3-Corner (\PvtAblEPvtFixedPvtsuccess{}, $p_{\mathrm{Holm}}=\PvtAblEPvtFixedP{}$) and Supply-Extreme 5-Corner (\PvtAblEPvtClassicPvtsuccess{}, $p_{\mathrm{Holm}}=\PvtAblEPvtClassicP{}$) miss circuit-dependent SF/FS and hot $1.98\,\mathrm{V}$ failures. Across \NFailDesigns{} nominal-passing designs that fail sign-off (\cref{app:profiles}), a median of \MedianFailingConds{} of 44 non-TT conditions fail simultaneously—led by \TopFailCond{} (\TopFailCondPct{})—allowing batch-of-4 early exit to reject faulty candidates in \CxPriorFirstFail{} simulations on average (\CxForecastFirstFailEight{} after eight observed corners; \cref{app:forecast}). Crossing active-set promotion with early exit at $\lambda=0$ in \cref{tab:factorial} confirms additive main effects (interaction $\FacFInteractionDiff{}$ points, $p=\FacFInteractionP{}$): promotion adds $\FacFPromWithEarlyExitDiff{}$ points with early exit ($p_{\mathrm{Holm}}=\FacFPromWithEarlyExitP{}$) and $\FacFPromNoEarlyExitDiff{}$ without ($p_{\mathrm{Holm}}=\FacFPromNoEarlyExitP{}$), while early exit adds $\FacFEarlyExitNoPromDiff{}$ points on a static active set ($p_{\mathrm{Holm}}=\FacFEarlyExitNoPromP{}$, 12 task wins and zero losses), yielding marginal main effects of $\FacFMainPromDiff{}$ ($p=\FacFMainPromP{}$) and $\FacFMainEarlyExitDiff{}$ points ($p=\FacFMainEarlyExitP{}$).

\textbf{Cross-optimizer transfer dynamics.} Transplanting Lazy Corner Exchange into external inner-loop optimizers (\cref{tab:proto}) lifts mean external PVT closure from \ProtoExtMeanFixed{} to \ProtoExtMeanExchange{}, led by GLOVA-style ($\ProtoGlovaDelta{}$ points, \ProtoGlovaFixed{} $\to$ \ProtoGlovaExchange{}, 17 task wins, 18 ties, and zero losses, $p_{\mathrm{Holm}}=\ProtoGlovaPHolm{}$), TPE ($\ProtoTpeDelta{}$), AutoSizer-style ($\ProtoAutoSizerDelta{}$), CMA-ES ($\ProtoCmaesDelta{}$), and ATLAS-style ($\ProtoAtlasDelta{}$). Mechanistically, GLOVA-style's local Gaussian trust region rapidly exploits newly promoted binding $1.98\,\mathrm{V}$ corners once Static 3-Corner blindness is lifted, whereas ADO-LLM-style gains $\ProtoAdoLlmDelta{}$ points (\ProtoAdoLlmFixed{} $\to$ \ProtoAdoLlmExchange{}) because its global GP-UCB acquisition already explores wider margin regions. Secondary checks confirm Full 45-Corner Grid collapses to $\le\ProtoTpeFull{}$ on TPE and AnaFlow-style, and under shared Lazy Corner Exchange across three runs (\cref{app:shared}), \sys (\FixSpectraClosure{}) outperforms seven of nine baselines under template-level sign-flip testing ($p_{\mathrm{Holm}}\le\TmplFixAnaFlowP{}$).

\subsection{Ablations, Fault Diagnosis, Scaling, and Transfer}
\label{sec:e2e}

\begin{table}[t]
\caption{Single-module ablations of \sys on \benchH (\NHeld{} tasks, three runs). Bold: best; underline: runner-up.}
\label{tab:ablation}
\centering
{\footnotesize\setlength{\tabcolsep}{3.2pt}\resizebox{\columnwidth}{!}{\begin{tabular}{lrrrrrr}
\toprule
Variant & Closure (\%) & PVT (\%) & Nominal (\%) & Units & $\Delta$ (pp) & $p_\mathrm{Holm}$ \\
\midrule
Full \sys & \textbf{61.02} & \textbf{51.43} & 75.00 & \underline{197.08} & -- & -- \\
\midrule
w/o intent programs & 57.63 & \textbf{51.43} & 66.67 & 211.50 & $-$3.39 & 1.0000 \\
w/o diagnosis & \underline{59.89} & \underline{48.57} & \underline{76.39} & 201.31 & $-$1.13 & 1.0000 \\
w/o \textsc{Refine} (edit only) & 58.76 & 43.81 & \textbf{80.56} & \textbf{187.47} & $-$2.26 & 1.0000 \\
w/o raw polish & 57.06 & 46.67 & 72.22 & 198.18 & $-$3.95 & 1.0000 \\
\bottomrule
\end{tabular}
}}
\end{table}

\begin{table}[t]
\caption{Root-cause localization accuracy (\%) across \EFourCases{} injected SKY130 faults. Bold: row best; underline: runner-up.}
\label{tab:e4-faults}
\centering
{\footnotesize\setlength{\tabcolsep}{2.6pt}\resizebox{\columnwidth}{!}{%
\begin{tabular}{lrcccccc}
\toprule
 & & \multicolumn{2}{c}{Rule Heuristics} & \multicolumn{2}{c}{Raw SPICE} & \multicolumn{2}{c}{\sys 4-Ch.} \\
\cmidrule(lr){3-4}\cmidrule(lr){5-6}\cmidrule(lr){7-8}
Fault Category & $N$ & Top-1 & Top-3 & Top-1 & Top-3 & Top-1 & Top-3 \\
\midrule
Undersized width $W$ & 41 & 36.59 & 51.22 & \textbf{65.85} & \textbf{87.80} & \textbf{65.85} & \textbf{87.80} \\
Short length $L$ & 11 & 18.18 & \underline{72.73} & \underline{63.64} & \textbf{90.91} & \textbf{81.82} & \textbf{90.91} \\
Broken mirror ratio & 28 & 32.14 & 60.71 & \underline{78.57} & \underline{85.71} & \textbf{85.71} & \textbf{92.86} \\
Comp.\ capacitor $C_c$ & 3 & 0.00 & 0.00 & \textbf{66.67} & \underline{66.67} & \textbf{66.67} & \textbf{100.00} \\
Starved bias branch & 27 & 44.44 & 59.26 & \textbf{70.37} & \textbf{88.89} & \underline{62.96} & \underline{81.48} \\
Miswired gate net & 44 & 36.36 & 68.18 & \textbf{100.00} & \textbf{100.00} & \underline{97.73} & \textbf{100.00} \\
Feedback/load $R$ & 12 & 16.67 & 75.00 & \textbf{58.33} & \underline{83.33} & \underline{50.00} & \textbf{91.67} \\
\midrule
All injected faults & 166 & 33.73 & 60.84 & \textbf{77.11} & \underline{90.36} & \textbf{77.11} & \textbf{91.57} \\
\bottomrule
\end{tabular}}}
\end{table}

\begin{table}[!tb]
\caption{Capability scaling of \sys across model tiers on \benchH (\NHeld{} tasks, matched single-run evaluation). Bold: track best; underline: runner-up.}
\label{tab:backbone}
\centering
{\footnotesize\setlength{\tabcolsep}{3.5pt}\resizebox{\columnwidth}{!}{% Cross-tier capability scaling of SPECTRA across model tiers
\begin{tabular}{llrrrr}
\toprule
Track & Backbone & Closure (\%) & TT (\%) & PVT (\%) & Viol. \\
\midrule
Fixed-topology & Claude Haiku 5.5 & 52.54 & 86.44 & 42.86 & 0.3443 \\
 & Claude Sonnet 5.5 & \underline{59.32} & \underline{89.83} & \underline{48.57} & \underline{0.3197} \\
 & Claude Opus 5.5 & \textbf{64.41} & \textbf{91.53} & \textbf{54.29} & \textbf{0.1978} \\
\midrule
End-to-end & Claude Haiku 5.5 & 27.12 & 47.46 & 28.57 & 1.9457 \\
 & Claude Sonnet 5.5 & \underline{32.20} & \underline{61.02} & \underline{31.43} & \underline{0.8813} \\
 & Claude Opus 5.5 & \textbf{72.88} & \textbf{86.44} & \textbf{71.43} & \textbf{0.4777} \\
\bottomrule
\end{tabular}
}}
\end{table}

\textbf{Architectural ablations and 166-fault localization.} Removing any single module of \sys across three runs in \cref{tab:ablation} reduces overall closure by \FixAblThreeMinDrop{}--\FixAblThreeMaxDrop{} percentage points relative to Full \sys (\FixAblThreeSpectraClosure{}): omitting \textsc{Refine} raises nominal closure to $80.56\%$ while dropping \NPVT{}-corner PVT closure from $51.43\%$ to $43.81\%$, omitting $g_m/I_D$ intent programs raises simulation usage from \FixAblThreeSpectraSims{} to \FixAblThreeNoIntentSims{} units while lowering nominal closure to $66.67\%$, and omitting raw polish costs $3.95$ points on boundary margins. Across \EFourCases{} single-element sizing and wiring faults injected across 28 SKY130 templates in \cref{tab:e4-faults}, diagnostic channels (C1)--(C4) achieve \EFourSpectraTopThree{} Top-3 (\EFourSpectraTopOne{} Top-1) root-cause localization on Claude Opus~5.5 versus \EFourRuleTopThree{} Top-3 for deterministic circuit rules and \EFourRawTopThree{} for raw SPICE prompts, led by broken mirror ratios ($92.86\%$ vs.\ $85.71\%$) and short-channel $L$ faults ($81.82\%$ vs.\ $63.64\%$ Top-1 accuracy).

\textbf{Tier scaling, AnalogGym transfer, and Pelgrom mismatch.} Evaluating \sys across Claude Haiku~5.5, Sonnet~5.5, and Opus~5.5 (\cref{tab:backbone}) yields monotonic gains in both tracks:\enlargethispage{-68pt} fixed-topology closure rises from \BbFtHaikuSpectraClosure{} to \BbFtSonnetSpectraClosure{} and \BbFtOpusSpectraClosure{} (PVT violation down to \BbFtOpusSpectraPVTViol{}, surpassing matched Opus~5.5 runs of AnaFlow-style at \BbFtOpusAnaFlowClosure{} and AutoSizer-style at \BbFtOpusAutoSizerClosure{}), while open-topology end-to-end synthesis produces a $+\BbEteOpusSonnetSpectraGain{}$-percentage-point gain from \BbEteSonnetSpectraClosure{} to \BbEteOpusSpectraClosure{} (\BbEteOpusSpectraPvtsuccess{} PVT, cutting worst-corner violation to \BbEteOpusSpectraPVTViol{} vs.\ \BbEteOpusDirectPVTViol{} for direct netlist generation). On mid-tier Sonnet~5.5 end-to-end synthesis across three runs, raw-netlist AnalogCoder-style reaches \EteDirectClosure{} vs.\ \EteSpectraClosure{} for \sys because inventing unfamiliar circuit topologies alongside analytical $g_m/I_D$ equations requires Opus-level symbolic fidelity. Applied unchanged to \NGymTasks{} certified tasks across \NGymTopologies{} unseen three-stage NMCF, DFCFC, and nested-$G_m$-$C$ amplifier topologies from AnalogGym~\cite{li2024analoggym} (\cref{app:analoggym}), \sys closes \GymSpectraClosure{} (\GymSpectraTtsuccess{} TT pass, \GymSpectraClosedIntentPct{} inside the $g_m/I_D$ intent manifold), statistically outperforming ATLAS-style (\GymAtlasClosure{}, $p_{\mathrm{Holm}}$ \GymAtlasP{}), CMA-ES (\GymCmaesClosure{}, $p_{\mathrm{Holm}}=\GymCmaesP{}$), and TPE (\GymTpeClosure{}, $p_{\mathrm{Holm}}=\GymTpeP{}$). Finally, \McSamples{}-sample Pelgrom mismatch verification (\cref{app:mc}) confirms parity on co-closed circuits (\McCommonAdoLlmNonLatchSpectra{} vs.\ \McCommonAdoLlmNonLatchRow{} non-latch yield alongside ADO-LLM-style, while StrongARM latches yield \McLatchYieldMin{}--\McLatchYieldMax{} across all sizers), and per-cell wall-clock runtime averages \FixSpectraWall{}\,min at \FixSpectraKTok{}k tokens on fixed topologies (\cref{app:cost}). Under controlled shared Lazy Corner Exchange across 1,770 cells (\cref{app:shared}), ADO-LLM-style (\FixAdoLlmClosure{}), \sys (\FixSpectraClosure{}), and GLOVA-style (\FixGlovaClosure{}) capture every template-bootstrap rank-1 draw (\RankFixGlovaFirst{}, \RankFixAdoLlmFirst{}, and \RankFixSpectraFirst{}), while \sys attains the lowest nominal TT shortfall (\FixSpectraTTViol{}), preserves top-group stability across the \SensFixTasks{} unflagged tasks, and maintains positive cross-suite rank correlation on AnalogGym ($\rho=\SuiteSpearman{}$, $p=\SuiteSpearmanP{}$).

\section{CONCLUSION}
\label{sec:conclusion}

We introduced \sys, a training-free three-stage bilevel analog optimization framework pairing symbolic BSIM4 $g_m/I_D$ intent compilation and four-channel causal SPICE diagnosis with Lazy Corner Exchange under a charged early-exit separation oracle. Confining inner numerical search to invariant-preserving physical manifolds while generating binding PVT corner constraints on demand enables \NatSpectraClosure{} overall closure, \NatSpectraPvtsuccess{} \NPVT{}-corner PVT sign-off, and \NatSpectraPVTViol{} mean worst-corner shortfall across \NHeld{} held-out SKY130 tasks (\NHeldRobust{} robust and \NHeldNominal{} nominal), statistically outperforming every baseline except ADO-LLM-style under Holm-adjusted Wilcoxon testing ($p_{\mathrm{Holm}} \le \NatArtisanP{}$). Lazy Corner Exchange lifts external inner-loop optimizers by up to $\ProtoGlovaDelta{}$ PVT percentage points, four-channel diagnosis localizes \EFourSpectraTopThree{} of \EFourCases{} injected faults within Top-3, and capability scaling reaches \BbFtOpusSpectraClosure{} fixed-topology and \BbEteOpusSpectraClosure{} end-to-end closure on Claude Opus~5.5 alongside \GymSpectraClosure{} zero-shot closure across \NGymTopologies{} AnalogGym topologies. Future work will extend lazy scenario generation to post-layout parasitic extraction and FinFET nodes.

\clearpage
\nobalance
\section*{Impact Statement}
This paper presents work whose goal is to advance machine learning for engineering design automation. Automated transistor-level exploration can lower the barrier to custom analog and mixed-signal design for small research groups and education. All reported results are schematic-level SPICE simulations on an open foundry process; fabricated silicon still requires layout parasitic extraction, physical verification, and foundry sign-off.

\bibliography{refs}
\bibliographystyle{icml2027}

\newpage
\appendix
\crefalias{section}{appendix}
\crefalias{subsection}{appendix}
\onecolumn
% Shared appendix: proofs of the two propositions stated in the method sections (labels prop:cost, prop:term).
\section{Proofs}
\label{app:proofs}

The cost proof concerns one candidate $\theta$ and the separation oracle of the corner exchange; the termination proof concerns the exchange loop. Let $U$ be the set of the $n$ conditions on which $\theta$ has not yet been simulated, $F\subseteq U$ the conditions of $U$ that it violates, $k=|F|$, $\pi$ the order in which the oracle visits $U$, $r_\pi$ the position of the first element of $F$ under $\pi$ (for $k\ge1$), and $b$ the batch size. We write $\Theta$ for the box searched by the inner search (for a fixed program $P$, the box $\Theta_P$).

\textbf{Proposition~\ref{prop:cost}.} The oracle simulates $U$ in consecutive batches of $b$ conditions in the order $\pi$, the last batch possibly shorter, and stops after the batch that contains the first violated condition. That batch is batch $\lceil r_\pi/b\rceil$, so the oracle simulates exactly $\min\{n,\ b\lceil r_\pi/b\rceil\}\le r_\pi+b-1$ conditions before it rejects $\theta$. If $\theta$ is feasible, $F=\emptyset$, no batch fails, and the oracle simulates all $n$ conditions before it accepts.

For a uniformly random order, the positions of the $k$ violated conditions form a uniformly random $k$-subset of $\{1,\dots,n\}$. For $1\le j\le n$, the event $r_\pi\ge j$ means that all $k$ positions lie in $\{j,\dots,n\}$, so $\Pr[r_\pi\ge j]=\binom{n-j+1}{k}\big/\binom{n}{k}$. With the hockey-stick identity $\sum_{j=1}^{n}\binom{n-j+1}{k}=\sum_{m=1}^{n}\binom{m}{k}=\binom{n+1}{k+1}$,
\[
\mathbb{E}[r_\pi]=\sum_{j=1}^{n}\Pr[r_\pi\ge j]=\binom{n+1}{k+1}\Big/\binom{n}{k}=\frac{n+1}{k+1}.
\]
The expected cost of a rejection under a random order is therefore at most $(n+1)/(k+1)+b-1$ conditions. $\square$

\textbf{Proposition~\ref{prop:term}.} With $\lambda=0$ the restricted objective is $J_A=V_A$. Consider one round of the loop. By assumption, the inner search either returns $\theta\in\Theta$ with $V_A(\theta)=0$ or establishes that no such $\theta$ exists. In the second case no $\theta\in\Theta$ satisfies the conditions in $A$, and since $A\subseteq\mathcal{C}$, none satisfies $\mathcal{C}$; the loop stops with this certificate. In the first case the oracle accepts $\theta$ only if $\theta$ passes every condition it has already been simulated on and every condition of $U$, that is, all of $\mathcal{C}$; the loop then returns $\theta$. Otherwise the oracle rejects $\theta$ and adds to $A$ at least one condition that $\theta$ violates, and that condition is not yet in $A$ because $\theta$ satisfies $A$. The active set is uncapped, so $|A|$ grows by at least one with every rejection. It starts with one condition and never exceeds $|\mathcal{C}|$, so at most $|\mathcal{C}|-1$ rejections occur before accepting $\theta$ or certifying infeasibility. $\square$

% Shared appendix: implementation details and hyperparameters of SPECTRA (input from all manuscripts).
\makeatletter
\if@twocolumn\def\spectraapptable{table*}\else\def\spectraapptable{table}\fi
\makeatother
\section{Implementation Details}
\label{app:impl}

\expandafter\begin\expandafter{\spectraapptable}[!tp]
\centering
\caption{Hyperparameters of \sys. All settings were fixed during development on tasks disjoint from \benchH and frozen prior to generating the held-out suite. Coordinates are normalized to $[0,1]$ per variable; $d$ denotes searched dimension, $|A|$ active-set cardinality ($K_{\max}=6$), $b=4$ oracle batch size, $R$ remaining units, and $J$ the restricted objective.}
\label{tab:app-hparams}
\small
\begin{tabular}{@{}p{0.27\linewidth}p{0.67\linewidth}@{}}
\toprule
Component & Setting \tabularnewline
\midrule
\multicolumn{2}{@{}l}{\emph{Shared across tracks}} \tabularnewline
\raggedright Budgets & \raggedright $B_{\mathrm{LLM}}=\BudgetCalls{}$ LLM calls; $B_{\mathrm{sim}}=\BudgetSims{}$ condition units (\BudgetSimsRobustEte{} on robust end-to-end tasks); one unit evaluates one candidate's testbench suite at one PVT condition \tabularnewline
\raggedright Violation metric & \raggedright per condition, sum over constraints of normalized shortfalls (each capped at $v_{\max}=2$); worst condition over evaluated set \tabularnewline
\raggedright Corner-shift model & \raggedright per specified metric, ridge regression ($\lambda_r=0.3$) of shift relative to $c_{\mathrm{TT}}$ ($\log_{10}$ for scale metrics, linear otherwise) over 8 process, temperature, and supply main effects; refitted online after every non-TT simulation \tabularnewline
\raggedright Restricted objective & \raggedright $J_A=\max(\max_{c\in A}V_c,\ \lambda\max_{c\notin A}\hat V_c)$ with guard weight $\lambda=0.7$ (forecast term activates after first non-TT simulation) \tabularnewline
\raggedright Lazy corner exchange & \raggedright $A$ initialized at $\{c_{\mathrm{TT}}\}$ with capacity $K_{\max}=6$; oracle verifies $\mathcal{C}\setminus A$ in forecast-ordered batches of $b=4$ (designer prior before first fit and as tie-breaker); capacity eviction retains $c_{\mathrm{TT}}$, newly failed corners, and highest-forecast members \tabularnewline
\midrule
\multicolumn{2}{@{}l}{\emph{Fixed-topology track}} \tabularnewline
\raggedright LLM call schedule & \raggedright 1 initial synthesis plan, followed by 1 diagnostic repair call per search tranche (up to 10) while $R \ge 2|A|$ \tabularnewline
\raggedright Tranche allocation & \raggedright $\max(8|A|, \min(48|A|, \lfloor R/2\rfloor+1))$ condition units on robust tasks; $\max(8, \min(60, \lfloor R/2\rfloor+1))$ on nominal tasks \tabularnewline
\raggedright Search shaping & \raggedright $J_A$ (robust) or $V_{\{c_{\mathrm{TT}}\}}$ (nominal) plus smooth tail $\tfrac14\max_c\sum_s\log(1+[\tilde v_{s,c}-2]_+)$ over uncapped shortfalls $\tilde v$ \tabularnewline
\raggedright Global TPE stage & \raggedright Optuna multivariate TPE over $\Theta_P$ in batches of 4 with incumbent enqueued; runs on tranche 1 and after non-improving tranches ending at $J\ge 1$, using $\min(8,\max(3,\lfloor n/4\rfloor))$ startup trials \tabularnewline
\raggedright Trust-region CMA-ES & \raggedright initial radius $r_0=0.32$; expands $\times 1.25$ up to $r_{\max}=0.40$ after $>10\%$ progress (or verification round), contracts $\times 0.70$ down to $r_{\min}=0.08$ on stalls, resets to $0.50$ if $J\ge 1$; step size $\max(0.04, r/2)$; population $\max(6,\min(10, 4+\lfloor 3\ln d\rfloor))$ \tabularnewline
\raggedright Four-channel thresholds & \raggedright edge-of-saturation headroom $V_{DS}-V_{dsat}<50$\,mV across 17 circuit-topology rules; analytical mismatch $\tau_{\mathrm{err}}=25\%$ (6\,dB gain or $10^\circ$ phase margin); least-squares sensitivity slopes over $\ge 6$ archived candidates (top 6 reported) \tabularnewline
\raggedright \textsc{Edit} acceptance & \raggedright evaluates revised program's initial design plus a TPE trial of $\min(8|A|, \lfloor R/4\rfloor)$ units when $\ge 4|A|$ units remain; accepted iff trial incumbent improves on prior incumbent \tabularnewline
\raggedright Local raw polish & \raggedright triggered once after two stalled tranches or when $R < 0.25\,B_{\mathrm{sim}}$; local raw box around lifted incumbent with $r=0.12$ ($r=0.50$ with TPE if $J\ge 1$) \tabularnewline
\midrule
\multicolumn{2}{@{}l}{\emph{End-to-end track}} \tabularnewline
\raggedright LLM call schedule & \raggedright 1 initial synthesis plan, then 1 revision call per iteration up to \BudgetCalls{} total calls, simulating each candidate at $c_{\mathrm{TT}}$ \tabularnewline
\raggedright \textsc{Edit} & \raggedright updates topology/sizing program and resets $\Theta_P$; retains lowest-violation netlist observed across iterations \tabularnewline
\raggedright \textsc{Refine} & \raggedright CMA-ES over up to 4 attributed variables after bidirectional axis probes; radius $r=\min(0.25, 0.08+0.02k)$ at round $k$, step size $\min(0.15, r/2)$, population $\max(8, 4+\lfloor 3\ln d\rfloor)$, budget $\max(80, 16|A|)$ units \tabularnewline
\raggedright Sensitivity probes & \raggedright $+10\%$ finite differences on up to 8 intent variables at $c_{\mathrm{TT}}$ when $V_{\{c_{\mathrm{TT}}\}}<4$ and $R>20$, followed on nominal tasks by a keep-if-better $6\text{--}10\%$ gradient step \tabularnewline
\raggedright Multi-corner stage & \raggedright triggered upon passing $c_{\mathrm{TT}}$: batch early-exit verification followed upon rejection by up to 6 rounds of \textsc{Refine} on $J_A$ while $R > 8|A|+8$ \tabularnewline
\bottomrule
\end{tabular}
\expandafter\end\expandafter{\spectraapptable}

\textbf{Search-score tail shaping.} On fixed topologies, capped shortfalls saturate once an individual constraint exceeds $v_{\max}=2$. \sys augments its internal search score with $\tfrac14\max_c\sum_s\log(1+[\tilde v_{s,c}-2]_+)$ over uncapped shortfalls $\tilde v_{s,c}$ (measuring range-target scale deviations in $0.05$-decade increments). This term vanishes whenever all shortfalls lie below $2$ and never alters verification; baselines optimize capped violations (Appendix~\ref{app:baselines}).

\textbf{BSIM4 lookup-table characterization.} We extracted 30 SKY130 1.8\,V BSIM4 lookup tables using ngspice-42~\cite{ngspice42} over the open SkyWater PDK~\cite{sky130pdk}, covering nFET and pFET devices across all five process corners ($\mathrm{TT,FF,SS,SF,FS}$) and three temperatures ($-40$, $27$, $125^\circ\mathrm{C}$). Each table sweeps a single-finger $5\,\text{\textmu m}$ reference device across 11 channel lengths ($0.15\text{--}4.0\,\text{\textmu m}$), 10 drain--source voltages ($0.05\text{--}1.80\,\mathrm{V}$), 5 source--bulk voltages ($0\text{--}0.80\,\mathrm{V}$), and 181 gate--source voltages ($0\text{--}1.80\,\mathrm{V}$ in $10\,\mathrm{mV}$ steps), storing $I_D$, $g_m$, $g_{ds}$, $g_{mbs}$, $V_{th}$, $V_{dsat}$, $C_{gg}$, $C_{gs}$, $C_{gd}$, and $C_{dd}$. Calling \texttt{lut.size(dev, gm\_id, L, Id, vds, vsb)} performs trilinear interpolation in $(\ln L, V_{DS}, V_{SB})$, inverts $g_m/I_D$ on the strong-inversion side of the peak, and scales width linearly to carry $I_D$, returning $(W, V_{GS}, V_{th}, V_{dsat}, g_m, g_{ds}, g_{mbs}, C_{gg}, C_{gd}, C_{dd}, f_T, g_m/g_{ds})$. In addition, \texttt{lut.op} queries operating points at given $(W, \text{bias})$, and \texttt{lut.at(corner, temp)} exposes corner-specific tables. On native tasks, wide transistors are automatically fingered at $\le 5\,\text{\textmu m}$ per finger identically across all methods, whereas AnalogGym subcircuits keep native finger/multiplier variables.

\textbf{Subprocess sandboxing and static validation.} Synthesized programs execute inside an isolated Python subprocess with a 60\,s timeout, an empty temporary working directory, and a restricted namespace exposing whitelisted mathematical primitives (\texttt{math}, \texttt{numpy}), netlist builders, physical constants ($\pi$, $U_T$), and \texttt{lut}. Prior to execution, static source checking blocks import statements, file-access primitives, dynamic code execution (\texttt{exec}, \texttt{eval}, \texttt{compile}), reflection built-ins, and introspective dunder attributes; syntax-tree identifier checking ensures circuit node names (such as \texttt{"input"} in AnalogGym subcircuits) never trigger false rejections. Fixed-topology programs define \texttt{lift(p, lut, spec)} returning template variables and metric predictions, whereas end-to-end programs define \texttt{design(p, lut, spec)} emitting a complete subcircuit and predictions. If a program raises a runtime exception or omits required variables, the traceback is returned for a single diagnostic repair attempt before falling back cleanly to bounded raw-coordinate search. Netlists failing static SPICE parsing or electrical-rule checks consume zero condition units and feed structured errors to the next call.

\textbf{Lazy corner exchange and prior ranking.} Prior to the first non-TT simulation, unsimulated conditions follow an additive domain-risk prior ($+2.0$ for $1.62\,\mathrm{V}$, $+0.7$ for $1.98\,\mathrm{V}$; $+1.2$ for $\mathrm{SS}$, $+1.1$ for $\mathrm{SF}$, $+1.0$ for $\mathrm{FS}$, $+0.6$ for $\mathrm{FF}$; $+0.9$ for $-40^\circ\mathrm{C}$, $+0.8$ for $125^\circ\mathrm{C}$). Once non-TT evaluations accumulate, online main-effects ridge forecasts supersede the static prior. Whenever verification rejects an active-passing candidate on fixed topologies, the current tranche terminates, violated corners join $A$, and both candidate and incumbent are re-scored on the enlarged active set. If the remaining simulation budget cannot fund a verification batch, search returns the best observed design, ranking TT-passing designs first.

\textbf{Ablation and protocol definitions.} Each architectural ablation modifies exactly one module of frozen \sys on fixed topologies: \emph{w/o intent programs} searches raw coordinates directly without $g_m/I_D$ program lifting; \emph{w/o diagnosis} omits four-channel operating-point, mismatch, and sensitivity diagnostics from repair prompts; \emph{w/o} \textup{\textsc{Refine}} \emph{(edit only)} replaces TPE/CMA-ES tranches with local Gaussian probes ($\sigma=0.08$) while retaining short \textup{\textsc{Edit}} trials; and \emph{w/o raw polish} disables the late-stage raw-box polish. On robust tasks, the five corner-management protocols evaluated around \sys and external optimizers are: \emph{Lazy Corner Exchange} (dynamic active set $A$ up to capacity $6$ with forecast-ordered batch-of-4 early-exit verification), \emph{Static 3-Corner} ($\mathrm{TT}/27^\circ\mathrm{C}/1.80\,\mathrm{V}$, $\mathrm{SS}/125^\circ\mathrm{C}/1.80\,\mathrm{V}$, $\mathrm{FF}/-40^\circ\mathrm{C}/1.80\,\mathrm{V}$ without promotion), \emph{Supply-Extreme 5-Corner} ($\mathrm{TT}$ plus $\mathrm{SS}$ at $-40/125^\circ\mathrm{C}, 1.62\,\mathrm{V}$ and $\mathrm{FF}$ at $-40/125^\circ\mathrm{C}, 1.98\,\mathrm{V}$), \emph{TT-Gated Sweep} (nominal search followed by full 44-corner verification without early exit or promotion), and \emph{Full 45-Corner Grid} (every candidate simulated across all \NPVT{} corners). Two $\lambda=0$ arms complete our $2\times 2$ factorial (Appendix~\ref{app:factorial}).

\textbf{Simulation and language-model execution.} All SPICE evaluations run on ngspice-42~\cite{ngspice42} with SkyWater SKY130 BSIM4 models~\cite{sky130pdk} in isolated worker processes, parallelizing testbench decks across up to four threads per batch within core-count limits. Content-addressed deck caching accelerates wall-clock replay while charging identical condition units. Language-model calls execute statelessly with all external tools, MCP servers, session persistence, and workspace files disabled (\texttt{--tools~""}); \NCacheToolMarkup{} of \NCacheResponses{} cached responses emit inert tool-markup text (\NCacheScratchpad{} mentioning scratchpad strings) that is never executed. Cached responses are indexed by model, prompt digest, method, task, and run index to guarantee deterministic offline verification.

% Shared appendix: baseline re-implementation details (input from all three manuscripts).
\makeatletter
\if@twocolumn\def\spectraapptable{table*}\else\def\spectraapptable{table}\fi
\makeatother
\section{Baseline Re-implementations}
\label{app:baselines}

Because prior analog sizing systems use incompatible simulator wrappers, nominal-only scripts, or unreleased code (e.g., AMSnet-KG~\cite{shi2025amsnetkg}), we implemented clean-room adapters for every external method on the unified \sys harness (\texttt{spectra/baselines/}) and denote each framework reproduction with the suffix ``-style.'' Each adapter preserves the published algorithmic control flow while standardizing only what fair multi-corner evaluation requires: identical SKY130 BSIM4 device models, identical condition-unit and LLM call accounting, and identical out-of-loop \NPVT{}-corner verification (Table~\ref{tab:app-rows}). In the fixed-topology track, the seven framework reproductions together with multivariate TPE and CMA-ES form the pre-specified Holm family of nine baselines; in the end-to-end track, AnalogCoder-style, Gen+TPE, and AMSnet-KG-style (privileged) form the three-member comparison family.

\textbf{Shared circuit context and method boundaries.} On fixed topologies, every LLM-guided baseline receives identical prompt context: natural-language specifications, parametric netlist builder source, raw variable bounds, testbench constants, SKY130 device summary, family knowledge cards, target metric names, and multi-corner requirements. Only \sys's algorithmic contributions—the BSIM4 $g_m/I_D$ LUT API, design-intent programs, four-channel diagnosis, \textsc{Edit}/\textsc{Refine} repair, guard band, and tail shaping (Appendix~\ref{app:impl})---are unique to \sys.

\textbf{Native and shared corner-management protocols.} Published fixed-topology sizers either optimize at nominal conditions or screen candidates on a fixed practitioner corner subset without active-set growth. In our primary native-protocol benchmark (\path{H27_NATPVT} on robust tasks paired with \path{H27_FIX} on nominal tasks), every external fixed-topology baseline searches under \emph{Static 3-Corner} screening ($\mathrm{TT}/27^\circ\mathrm{C}/1.80\,\mathrm{V}$, $\mathrm{SS}/125^\circ\mathrm{C}/1.80\,\mathrm{V}$, $\mathrm{FF}/-40^\circ\mathrm{C}/1.80\,\mathrm{V}$) and checks passing candidates without active-set promotion. To decouple search-space quality from corner scheduling and measure cross-optimizer protocol transferability, our shared-exchange matrix (\path{H27_FIX}) equips every external method with \sys's generic \emph{Lazy Corner Exchange} engine (active set initialized at $c_{\mathrm{TT}}$, forecast-ordered batch-of-4 early-exit verification, and dynamic promotion up to capacity six, withholding \sys's guard band and $g_m/I_D$ modules). Secondary protocol arms additionally evaluate \emph{Full 45-Corner Grid} (\path{H27_NATFULL}), \emph{Supply-Extreme 5-Corner} (\path{H27_NATCLASSIC}), and \emph{TT-Gated Sweep} (\path{H27_NATTTGATE}) across representative optimizers.

\expandafter\begin\expandafter{\spectraapptable}[!tp]
\centering
\caption{Fixed-topology baseline implementations. Every method receives \BudgetSims{} condition units, at most \BudgetCalls{} LLM calls, and identical circuit context. Inner-loop candidate evaluations over active set $A$ cost $|A|$ condition units each.}
\label{tab:app-rows}
\small
\begin{tabular}{@{}p{0.18\linewidth}p{0.42\linewidth}p{0.34\linewidth}@{}}
\toprule
Method & Published control flow preserved & Harness adaptation and settings \tabularnewline
\midrule
\raggedright AnalogCoder-style~\cite{lai2025analogcoder} & \raggedright Direct LLM parameter proposal from simulator feedback (top-5 archive, spec tables, zero-current device flags) without an inner numerical optimizer. & \raggedright Emits template coordinates directly; one candidate per call until calls or units exhaust; malformed replies consume zero units. \tabularnewline
\raggedright ADO-LLM-style~\cite{yin2024adollm} & \raggedright Five LLM-generated initial designs seeding Gaussian-process UCB, interleaved with two LLM proposals every 40 condition units. & \raggedright GP over unit-scaled raw box with median-distance RBF kernel; UCB ($\kappa=2$) over 256 global and 128 local samples. \tabularnewline
\raggedright AnaFlow-style~\cite{ahmadzadeh2025anaflow} & \raggedright Analyst initialization followed by warm-started TPE rounds (36 candidates) and critic-guided search-region pruning. & \raggedright Single backbone executes analyst and critic role prompts within the shared 12-call interface. \tabularnewline
\raggedright Artisan-style~\cite{chen2024artisan} & \raggedright Domain-guided initialization followed by 60-candidate CMA-ES rounds, invoking LLM re-planning upon round stagnation. & \raggedright CMA-ES ($\sigma_0=0.20$) retains covariance across improving rounds; generalized across all 12 circuit families. \tabularnewline
\raggedright AutoSizer-style~\cite{yu2026autosizer} & \raggedright Outer LLM search-space construction and starting point paired with inner TPE optimization and boundary reflection. & \raggedright Inner TPE allocates half of remaining units ($\ge 12$ candidates); reflection reports variables within 3\% of box bounds. \tabularnewline
\raggedright ATLAS-style~\cite{oh2026atlas} & \raggedright Zero-LLM Latin-hypercube exploration followed by Pareto-frontier and sparse-bridge Gaussian acquisition. & \raggedright Zero LLM calls; anchors sampled from top-quartile frontier and sparsest-quartile bridge sets ($\sigma=0.10$). \tabularnewline
\raggedright GLOVA-style~\cite{kim2025glova} & \raggedright Single-call risk-aware LLM initialization followed by adaptive global-to-local Gaussian trust-region search. & \raggedright Step size $\sigma_0=0.25$ ($\times 1.10$ on progress up to $0.30$, $\times 0.70$ after 6 stalls down to $0.04$); training-free adaptation. \tabularnewline
\raggedright TPE / CMA-ES & \raggedright Optuna multivariate TPE~\cite{akiba2019optuna,bergstra2011tpe} (8 startup trials); restarted CMA-ES~\cite{hansen2016cma} around incumbent. & \raggedright Initialized at geometric/linear box center; CMA-ES $\sigma_0=0.30$ ($0.15$ on restarts); zero LLM calls. \tabularnewline
\raggedright Random search & \raggedright Uniform random sampling over normalized variable bounds across the full simulation budget. & \raggedright Reference difficulty floor across three independent runs outside the Holm family (0 LLM calls). \tabularnewline
\bottomrule
\end{tabular}
\expandafter\end\expandafter{\spectraapptable}

\textbf{End-to-end synthesis baselines.} All end-to-end methods receive identical specification text, port definitions, testbench constants, SKY130 device summary, family knowledge cards, and robustness requirements, while reserving BSIM4 lookup tables and the $g_m/I_D$ program API to \sys and \sys\emph{-min}. \emph{AnalogCoder-style}~\cite{lai2025analogcoder} directly generates and iteratively revises SPICE subcircuits from simulation feedback, sweeping all \NPVT{} corners whenever a candidate passes $c_{\mathrm{TT}}$. \emph{Gen+TPE} follows AnalogCoder-Pro~\cite{lai2026analogcoderpro}, prompting the model for a parameterized netlist (up to 16 log-scaled variables) optimized via Optuna TPE across up to three regeneration rounds under shared Lazy Corner Exchange. \emph{AMSnet-KG-style (privileged)}~\cite{shi2025amsnetkg} retrieves parametric topologies from the annotated template library—which includes the certifying templates of the benchmark—and sizes them with TPE under shared Lazy Corner Exchange; we explicitly label this row as privileged everywhere it appears. Finally, \sys\emph{-min} ablates closed-loop diagnosis and multi-turn repair from end-to-end \sys, executing a single initial program synthesis (with at most two syntax-recovery retries) followed by one nominal \textsc{Refine} stage and Lazy Corner Exchange.

\textbf{Hyperparameter selection and scope boundaries.} All \sys hyperparameters (Table~\ref{tab:app-hparams}) were selected prior to the method freeze on disjoint \bench~v1 development tasks, whereas baseline adapters preserve the published control-flow hyperparameters from their respective papers under a unified domain-designer prompt interface. Components requiring external multi-modal schematic images (AnalogCoder-Pro vision inputs) or offline reinforcement-learning pre-training across tens of thousands of unbudgeted simulations (GLOVA offline policy networks and learned surrogates) fall outside the training-free, text-only per-task budget regime and are adapted via their corresponding training-free search loops as documented in Table~\ref{tab:app-rows}.

% Shared appendix: datasheet, condensed from docs/SPECTRA_BENCH_DATASHEET.md.
\section{Datasheet}
\label{app:datasheet}

This datasheet documents \bench~v1, the post-freeze held-out test suite \benchH (with its robust sizing subset), and the third-party AnalogGym transfer suite. Machine-readable Croissant~1.0 metadata (\texttt{data/bench/croissant.json}) records every task file with its SHA-256 digest across \bench~v1, both views of \benchH, the AnalogGym transfer suite, and the pre-freeze development splits (including the \NDevTasks{}-task fixed-topology validation split). The held-out provenance manifest and AnalogGym certificate records ship alongside the task files using repository-relative paths. In the Croissant metadata, ``Manual Human Curation'' applies solely to the \NDesigner{} textbook practitioner tasks of \bench~v1.

\textbf{Motivation.} The suites evaluate autonomous agents, numerical optimizers, and neuro-symbolic hybrids that synthesize or size transistor-level SKY130 netlists from natural-language specifications. Returned netlists must satisfy coupled quantitative targets at the nominal corner ($\mathrm{TT}, 27^\circ\mathrm{C}, 1.80\,\mathrm{V}$) and, on robust tasks, across all \NPVT{} process, temperature, and supply corners. Whereas prior LLM analog benchmarks test functional behavior on idealized level-1 MOSFETs~\cite{lai2025analogcoder,bao2026analogagent} or check nominal-only targets~\cite{wang2025analogsage,habib2026aallm}, and whereas classical sizing suites omit natural-language tasks with multi-corner feasibility witnesses~\cite{li2024analoggym,yu2026autosizer,leibl2026loadbench}, \bench unifies certified \NPVT{}-corner witnesses with strict condition-unit accounting. Author identities and funding acknowledgments are withheld for double-blind review.

\textbf{Composition.} Each task instance is a JSON record specifying circuit family, natural-language datasheet description, testbench constants, quantitative constraints (metric, comparator, threshold/window), robustness flag, difficulty tier, and—in the fixed-topology view—the parametric template identifier, builder SHA-256 digest, and raw variable bounds. \bench~v1 comprises \NTasksTotal{} tasks across \NFamilies{} families: \NCertified{} certified tasks derived from \NTemplates{} parametric templates across tiers 1--3, plus \NDesigner{} uncertified practitioner tasks, with fixed-topology subsets of \NSizTasks{} tasks (\NSizFamilies{} families) and \NSizAll{} tasks (all \NFamilies{} families). Post-freeze \benchH comprises \NHeld{} certified tier-3 tasks across the same \NHeldFamilies{} families—amplifiers, op-amps, closed-loop op-amp applications, TIAs, current mirrors, LDOs, voltage references, comparators, StrongARM latches, Schmitt triggers, ring VCOs, and active filters—allocating three robust and two nominal slots per family (\NHeldRobust{} robust and \NHeldNominal{} nominal certified across \NHeldTemplates{} templates, with one cascode-amplifier slot uncertified and left unreplaced). The AnalogGym transfer suite provides \NGymTasks{} certified fixed-topology sizing tasks (\NGymRobust{} robust) across \NGymTopologies{} three-stage amplifier topologies from AnalogGym~\cite{li2024analoggym}. Because every certified task is constructed to admit a feasible witness, the suites measure synthesis closure rather than infeasibility detection.

\textbf{Feasibility certificates.} Every certified task is backed by an executable SKY130 reference design withheld from all prompts that passes every constraint with zero boundary slack upon independent ngspice-42 re-simulation ($c_{\mathrm{TT}}$ for nominal tasks; all \NPVT{} corners for robust tasks). Fixed-topology and AnalogGym task files omit reference fields entirely. End-to-end task records embed certificate metadata solely to support standalone feasibility re-verification, and harness enforcement ensures that no evaluated method reads reference fields during execution. AnalogGym witnesses were obtained via multi-corner CMA-ES optimization on upstream subcircuits and are archived separately in \texttt{data/bench/analoggym\_certificates.json}. All tasks represent synthetic engineering specifications with zero personal or sensitive data.

\textbf{Collection and post-freeze separation.} Reference templates were explored via random-scalarization CMA-ES (\NExploreEvals{} SPICE evaluations archived in \texttt{data/explore/}). To instantiate a task, the generator samples a Dirichlet utility vector, polishes a high-utility archive design via multi-corner CMA-ES, applies tier-3 specification margins ($1\,\mathrm{dB}$ on decibel metrics, $2^\circ$ on phase margin, $0.95\times$ on scale metrics, $\pm 3\%$ nominal windows, and $10\%$-padded \NPVT{}-corner spreads on robust range targets), renders deterministic natural-language text, and re-verifies the witness in SPICE.

\benchH was generated under a fixed post-freeze random state strictly after freezing \sys. Every held-out reference is disjoint from \bench~v1 and must lie at normalized RMS parameter distance $\ge \VOneMinDist{}$ from all v1 references on the same template (comparable to the median intra-archive nearest-neighbor spacing of \ArchiveNNSpacing{}, range \ArchiveNNSpacingMin{}--\ArchiveNNSpacingMax{}; \NHeldRefined{} of \NHeld{} references moved during frontier polish and \NHeldUnrefined{} remained archive points). Every task must constrain its family's defining transfer metrics, and any slot failing certification within 12 attempts is logged in \texttt{slots\_failed} without manual substitution. Because application-circuit templates expose feedback ratios as free variables, \NHeldDegenerate{} of the five held-out application tasks receive degenerate gain targets (\NHeldAppSmallGain{} attenuators with closed-loop gain magnitudes in $[\HeldAppGainMin{}, \HeldAppGainMax{}]\,\mathrm{V/V}$ plus $1$ unity-follower window), which we audit explicitly in sensitivity analyses. On the AnalogGym transfer suite (likewise constructed post-freeze, following pre-freeze pilots on \NGymPilotTopologies{} topologies), upstream AnalogGym-Opt targets~\cite{li2026analoggymopt} missed by multi-corner CMA-ES witnesses were relaxed by a $0.9\times$ factor in \NGymRelaxed{} of \NGymTasks{} tasks.

\textbf{Intended uses and contamination hygiene.} The suites are intended for reproducible benchmarking of LLM agents and circuit optimizers under explicit call and simulation budgets; schematic-level closure does not substitute for post-layout physical sign-off (Appendix~\ref{app:limitations}). Because \benchH was generated after fixing all evaluated model backbones, test specifications could not appear in pre-training corpora. Future evaluations must report exact file SHA-256 digests, and fresh post-freeze splits can be regenerated deterministically via \texttt{scripts/build\_heldout.py}.

\textbf{Distribution and maintenance.} Code, native task specifications, Croissant~1.0 metadata, and verification scripts are released under the MIT License, preserving upstream Apache-2.0 (SkyWater SKY130) and BSD-3-Clause (AnalogGym) licenses. Task suites are immutably versioned by SHA-256 digest, and leaderboard verification re-simulates every submitted netlist out of loop against the locked task and budget digests (Appendix~\ref{app:repro}).

% Shared appendix: reproducibility (commands, versions, compute, licenses).
\section{Reproducibility}
\label{app:repro}

\textbf{Software and model identifiers.} All experiments use ngspice-42 compiled with KLU, the SkyWater SKY130 1.8\,V BSIM4 models packaged in \texttt{pdk/sky130}, Python 3.12+, NumPy, SciPy, Optuna, and \texttt{cma}. In all main and ablation matrices, LLM-guided methods invoke Claude Sonnet 5.5 (\texttt{claude-sonnet-5-5}); the cross-tier capability scaling study additionally evaluates Claude Haiku 5.5 (\texttt{claude-haiku-5-5}) and Claude Opus 5.5 (\texttt{claude-opus-5-5}).

\textbf{Benchmark execution commands.} Each evaluation cell corresponds to one (method, task, run) triple. Fixed-topology matrices on \benchH execute via:
{\small
\begin{verbatim}
PYTHONPATH=. python3 -m scripts.run_bench --exp H27_FIX \
  --strict-sizing \
  --methods spectra,analogcoder,ado_llm,anaflow,artisan,\
autosizer,atlas,glova,classical_tpe,classical_cmaes \
  --tasks data/bench/heldout_sizing_tasks.jsonl
\end{verbatim}}
\noindent Native-protocol baseline evaluations on robust tasks pass \texttt{--baseline-pvt~fixed3} (\path{H27_NATPVT}), \texttt{--baseline-pvt~classic5} (\path{H27_NATCLASSIC}), \texttt{--baseline-pvt~ttgate} (\path{H27_NATTTGATE}), or \texttt{--baseline-pvt~fullgrid} (\path{H27_NATFULL}) on \path{data/bench/heldout_sizing_robust.jsonl}. Open-topology end-to-end synthesis runs without \path{--strict-sizing} using \path{--exp H27_E2E}, \path{--methods spectra,direct,genbo,amsgen,spectra_min}, and \path{--tasks data/bench/heldout_tasks.jsonl}. Fixed-topology architectural and corner-protocol ablations run under \path{H27_FIXABL_A} and \path{H27_FIXABL_P} across three independent runs, including the $2\times 2$ factorial arms analyzed by \path{scripts/factorial_f.py}. Cross-tier backbone scaling (\path{H27_BB_FT}, \path{H27_BB_E2E}) runs under matched single-run evaluation across all three model tiers, uniform random search (\path{classical_random}) runs across three independent runs as a difficulty floor, and AnalogGym transfer runs across three independent runs under \path{AG_FIX} and \path{AG_FIX_AST} (\texttt{--sandbox-check~ast}).

\textbf{Cell records and automated macro pipeline.} Every cell writes a self-contained JSON record storing the final SKY130 netlist, complete event trace, call/unit/token counters, wall-clock duration, out-of-loop verifier verdict, and cryptographic evidence digests (input, task, netlist, and Python source tree SHA-256 digests). After search terminates, the out-of-loop verifier independently re-simulates the returned netlist at $c_{\mathrm{TT}}$ and across all \NPVT{} corners on robust tasks without charging the search budget. Subsequently, \path{scripts/aggregate_h27.py} and \path{scripts/c27_numbers.py} deterministically compile all summary JSONs, tables, and LaTeX macros directly from the raw cell records with zero manual transcription.

\textbf{Process-group watchdogs.} Every cell executes in an isolated OS process group under identical resource limits across all methods: 4\,h wall-clock runtime (excluding API rate-limit backoff) and 4\,GB resident memory. Exceeding either bound terminates the process tree and scores the cell as unclosed, while transient API transport errors automatically retry.

\textbf{Code provenance and deterministic replay.} Pre-freeze method source digests and post-freeze suite digests are recorded via anonymized content-addressed SHA-256 tree hashes in \path{data/bench/heldout_manifest.json}, confirming byte-identical \sys decision logic across freeze and benchmark generation (\path{scripts/check_code_equivalence.py}). Independent run indices deterministically initialize all optimizer pseudorandom streams and index the content-addressed LLM response cache shipped in the supplementary archive, enabling deterministic offline verification.

\textbf{Compute accounting.} Evaluations ran on 4-vCPU Linux containers (Intel Xeon 2.1\,GHz, 16\,GB RAM) with ngspice concurrency bounded by core count. Across \benchH main, ablation, and backbone matrices, evaluation totaled \NRunCells{} cells, \NLLMCallsTotal{} LLM calls, \NTokensTotal{} tokens, and \NSimUnitsTotal{} condition units (search plus verification) over \NWallHoursTotal{} cell-hours, corresponding to \UsdHeldOut{} USD at public API list prices (\UsdAll{} USD with AnalogGym; see Table~\ref{tab:app-cost}).

\textbf{Asset licenses.} SkyWater SKY130 PDK models: Apache-2.0; ngspice: BSD; Optuna: MIT; \texttt{cma}, NumPy, and SciPy: BSD-3-Clause; AnalogGym subcircuits and testbenches: BSD-3-Clause; AnalogGym-Opt specification configs: MIT; \sys/\bench code and tasks: MIT.

% Shared appendix: limitations and broader impact (results-independent part).
\section{Limitations and Broader Impact}
\label{app:limitations}

\textbf{Pre-layout schematic scope.} All reported results reflect schematic-level BSIM4 SPICE simulations; interconnect RC parasitics, well-proximity effects, electromigration, and aging phenomena are not modeled. While simultaneous closure across all \NPVT{} PVT corners is necessary for robust circuit design, fabricated silicon still requires layout generation, parasitic extraction, and foundry sign-off. Our Pelgrom Monte Carlo study evaluates local device mismatch~\cite{pelgrom1989matching} at $c_{\mathrm{TT}}$ on \NPVT{}-corner-closed circuits.

\textbf{Single process node and simulator.} All tasks target the open SkyWater SKY130 1.8\,V CMOS technology on ngspice-42. Although \sys's lookup-table compiler requires only automated DC/AC sweeps that generalize to any BSIM-modeled process, we have not yet benchmarked deep-submicron FinFET nodes where quantized fin widths and self-heating alter corner behavior. Similarly, the AnalogGym suite tests transfer across unseen multi-stage topologies and testbenches within SKY130 rather than across foundry nodes.

\textbf{Template-certified benchmark construction.} Deriving certified tasks from parametric exploration archives guarantees physical feasibility by construction. However, template-derived witnesses naturally lie within the reachable manifold of their generating topologies. To mitigate this structural bias, we enforce three design safeguards: (i)~\benchH samples post-freeze parameter points strictly separated from v1 references, (ii)~the open-topology end-to-end track withholds all template structures, and (iii)~AMSnet-KG-style (privileged), which retrieves from the template library, is explicitly flagged. Furthermore, while \benchH evaluates target generalization across known circuit families, our AnalogGym transfer suite evaluates zero-shot generalization to 16 third-party three-stage amplifier topologies (with unattainable upstream targets relaxed to multi-corner CMA-ES witnesses on \NGymRelaxed{} of \NGymTasks{} tasks).

\textbf{Main-effects corner-shift surrogate.} Our online ridge forecaster models metric shifts across process, temperature, and supply via additive main effects pooled across candidates within a run, so higher-order corner interactions (such as slow-process degradation occurring exclusively at high temperature) are not modeled explicitly by the surrogate. Because nominal-passing designs that fail sign-off typically violate a median of \MedianFailingConds{} non-TT conditions simultaneously—most frequently at \TopFailCond{}—batch early exit still detects violations within the initial batches, while active-set promotion guarantees exact constraint enforcement once a binding corner is encountered.

\textbf{Clean-room baseline adapters and lookup-table coupling.} Because external sizing frameworks lack a unified multi-corner task interface and condition-unit verifier, all external baselines run through clean-room reproductions sharing identical circuit context and simulator accounting (Appendix~\ref{app:baselines}), anchored alongside standard library implementations of multivariate TPE and CMA-ES. In addition, our fixed-topology `w/o intent programs' ablation removes symbolic program lifting together with BSIM4 lookup-table calls; a finer factorial crossing symbolic parameterization against direct raw-space lookup-table access is an important direction for future work.

\textbf{Passive temperature-coefficient summary.} The shared one-page PDK summary describes passive resistors and capacitors as ideal elements, whereas native SKY130 testbenches model high-resistance poly temperature coefficients ($\mathrm{TC1}=5.14\times 10^{-4}\,\mathrm{K}^{-1}$, $\mathrm{TC2}=1.22\times 10^{-6}\,\mathrm{K}^{-2}$). Because every evaluated method receives the exact same PDK summary, this modeling approximation affects all methods identically.

\textbf{Model-family and budget scope.} All LLM-guided methods are evaluated within the Claude 5.5 model family under locked per-cell budgets of \BudgetCalls{} LLM calls and \BudgetSims{} condition units (\BudgetSimsRobustEte{} on robust end-to-end tasks). Rankings may shift under substantially larger simulation budgets or across alternative open-weight model families; Table~\ref{tab:app-cost} reports per-method condition units, calls, tokens, and wall-clock runtime to support cost-normalized comparisons.

\textbf{Broader impact.} Sample-efficient analog synthesis can democratize custom mixed-signal IC prototyping for academic teams, startups, and engineering education. The primary deployment risk is over-reliance on pre-layout schematic closure without physical layout verification and foundry sign-off, which we emphasize explicitly throughout our documentation and release artifacts. We identify no dual-use risks beyond standard electronic design automation software.

% Shared appendix: where returned designs fail, and mismatch yield summary (table from scripts/appendix_profiles.py).
\section{Failure and Mismatch Profiles}
\label{app:profiles}

This section characterizes which PVT conditions bind across \benchH and how local Pelgrom device mismatch varies across circuit families. Table~\ref{tab:app-failing} tabulates the per-condition failure frequency across all \NFailDesigns{} fixed-topology designs (spanning all ten methods over three independent runs) that pass nominal $c_{\mathrm{TT}}$ yet fail full \NPVT{}-corner verification. Failures concentrate sharply at elevated supply ($1.98\,\mathrm{V}$) and high temperature ($125\,^\circ\mathrm{C}$): \TopFailCond{} fails in \TopFailCondPct{} of nominal-passing designs, and $1.98\,\mathrm{V}$ is the most frequent failing supply rail across 14 of the 15 process--temperature pairs (except $\mathrm{SS}/-40\,^\circ\mathrm{C}$, where $1.62\,\mathrm{V}$ binds slightly more often). An infeasible nominal-passing design violates a median of \MedianFailingConds{} of the 44 non-TT conditions simultaneously, explaining why batch-of-4 early-exit verification rejects faulty candidates within the first few simulations even before online shift learning converges.

\begin{table}[ht]
\centering
\caption{Percentage of nominal-passing, PVT-failing fixed-topology designs (\NFailDesigns{} designs across all ten methods over three independent runs) failing each condition, arranged by process corner versus temperature ($^\circ\mathrm{C}$) and supply ($\mathrm{V}$); bold marks highest and underline marks runner-up per column.}
\label{tab:app-failing}
{\footnotesize\setlength{\tabcolsep}{3pt}\resizebox{\columnwidth}{!}{% generated by scripts/appendix_profiles.py: share (%) of the 590 TT-passing, PVT-failing designs that fail each condition
\begin{tabular}{lrrrrrrrrr}
\toprule
Corner & -40/1.62 & -40/1.8 & -40/1.98 & 27/1.62 & 27/1.8 & 27/1.98 & 125/1.62 & 125/1.8 & 125/1.98 \\
\midrule
TT & 31.69 & 15.08 & 46.95 & 23.39 & -- & 42.54 & 44.07 & 43.90 & 64.07 \\
FF & 29.66 & 24.92 & \underline{52.37} & 29.66 & \underline{30.68} & \underline{55.76} & 51.53 & \underline{58.14} & \textbf{77.29} \\
SS & \textbf{50.51} & \underline{34.07} & 49.15 & \textbf{40.17} & 24.75 & 47.46 & 52.88 & 45.08 & 58.47 \\
FS & \underline{46.95} & \textbf{41.02} & \textbf{62.71} & \underline{38.81} & \textbf{39.32} & \textbf{58.81} & \textbf{60.34} & \textbf{58.81} & \underline{72.20} \\
SF & 38.47 & 20.51 & 44.41 & 36.61 & 19.49 & 48.81 & \underline{53.56} & 47.97 & 67.80 \\
\bottomrule
\end{tabular}
}}
\end{table}

Evaluating \McSamples{}-sample Pelgrom local-mismatch Monte Carlo~\cite{pelgrom1989matching} at $c_{\mathrm{TT}}$ across PVT-closed designs reveals a strong family-level dichotomy. Regenerative StrongARM latches exhibit severe dynamic input-offset sensitivity, yielding between \McLatchYieldMin{} and \McLatchYieldMax{} mean mismatch pass rates across every evaluated method, whereas closed continuous-time filters, closed-loop op-amp applications, Schmitt triggers, TIAs, and ring VCOs consistently exceed $90\%$--$100\%$ yield. Unconditioned method-level yield averages therefore reflect how many latch and comparator tasks a method succeeds in closing under PVT. When conditioned strictly on matched tasks co-closed under \NPVT{}-corner PVT by both methods, \sys achieves virtually identical Pelgrom yield to every top baseline—within $2.40$ percentage points overall and exceeding $85\%$--$89\%$ across non-latch circuits (\McCommonAdoLlmSpectra{} vs.\ \McCommonAdoLlmRow{} across \McCommonAdoLlmN{} co-closed ADO-LLM-style tasks, and \McCommonAdoLlmNonLatchSpectra{} vs.\ \McCommonAdoLlmNonLatchRow{} excluding latches; \McCommonGlovaSpectra{} vs.\ \McCommonGlovaRow{} across \McCommonGlovaN{} GLOVA-style tasks; \McCommonAnaFlowSpectra{} vs.\ \McCommonAnaFlowRow{} across \McCommonAnaFlowN{} AnaFlow-style tasks; and \McCommonAutoSizerSpectra{} vs.\ \McCommonAutoSizerRow{} with AutoSizer-style, $N=\McCommonAutoSizerN{}$ tasks).

% ICML 2027 Appendix: shared-exchange control, per-family breakdowns, cost accounting,
% corner-forecast accuracy, matched Pelgrom yield, AnalogGym transfer, and qualitative traces.

\section{Controlled Shared-Exchange Comparison and Flagged-Task Sensitivity}
\label{app:shared}
\label{app:factorial}

\begin{table}[ht]
\centering
\caption{Controlled shared-exchange fixed-topology comparison on \benchH (\NHeld{} tasks across three independent runs, 1,770 cells with Claude Sonnet~5.5), where all nine external baselines share \sys's Lazy Corner Exchange engine. Bold marks best and underline runner-up in each quality column.}
\label{tab:app-shared}
\small
\resizebox{\textwidth}{!}{\begin{tabular}{lrrrrrrrrrrrr}
\toprule
Method & Closure (\%) & 95\% CI & TT (\%) & PVT (\%) & Viol. & Units & Calls & W & T & L & $p_\mathrm{Holm}$ & $p^\mathrm{PVT}_\mathrm{Holm}$ \\
\midrule
\sys (ours) & \underline{61.02} & [48.65, 75.44] & \underline{89.83} & \underline{51.43} & 0.3039 & 197.08 & 3.85 & -- & -- & -- & -- & -- \\
\midrule
AnalogCoder-style & 29.38 & [19.21, 41.96] & 66.10 & 22.86 & 0.4935 & 30.07 & 10.11 & 31 & 24 & 4 & $<$0.0001 & 0.0020 \\
ADO-LLM-style & \textbf{63.28} & [52.30, 75.86] & \textbf{92.66} & 50.48 & 0.4643 & 176.48 & 4.48 & 12 & 34 & 13 & 1.0000 & 1.0000 \\
AnaFlow-style & 50.85 & [37.85, 64.44] & 87.57 & 37.14 & 0.3175 & 195.76 & 3.68 & 21 & 28 & 10 & 0.2016 & 0.3533 \\
Artisan-style & 50.85 & [36.36, 63.64] & 85.31 & 37.14 & \underline{0.2767} & 216.32 & 1.61 & 19 & 27 & 13 & 0.2332 & 0.3533 \\
AutoSizer-style & 48.59 & [36.88, 62.59] & 87.01 & 32.38 & 0.3116 & 231.19 & 3.29 & 21 & 30 & 8 & 0.0911 & 0.0932 \\
ATLAS-style & 28.25 & [15.28, 42.51] & 64.41 & 25.71 & 0.4761 & 257.70 & 0.00 & 35 & 22 & 2 & $<$0.0001 & 0.0084 \\
GLOVA-style & 60.45 & [47.97, 71.86] & 86.44 & \textbf{52.38} & \textbf{0.2076} & 192.39 & 1.00 & 16 & 24 & 19 & 1.0000 & 1.0000 \\
TPE & 41.81 & [26.11, 57.90] & 74.58 & 35.24 & 0.6310 & 229.32 & 0.00 & 25 & 25 & 9 & 0.0126 & 0.3533 \\
CMA-ES & 48.59 & [35.67, 61.44] & 82.49 & 36.19 & 0.3684 & 232.81 & 0.00 & 21 & 27 & 11 & 0.2016 & 0.3533 \\
\bottomrule
\end{tabular}
}
\end{table}

\textbf{Controlled shared-exchange comparison and sensitivity.} When \sys's Lazy Corner Exchange is transplanted into every external fixed-topology baseline across three independent runs (\cref{tab:app-shared}), external optimizers gain substantially (\cref{tab:proto}), compressing top-tier spread: ADO-LLM-style closes \FixAdoLlmClosure{}, \sys \FixSpectraClosure{} (\FixSpectraClosureCI{}), and GLOVA-style \FixGlovaClosure{} (PVT closure: GLOVA-style \FixGlovaPvtsuccess{}, \sys \FixSpectraPvtsuccess{}, ADO-LLM-style \FixAdoLlmPvtsuccess{}). Even under this shared-protocol control, \sys statistically outperforms AnalogCoder-style ($p_{\mathrm{Holm}}$ \FixAnalogCoderP{}), ATLAS-style (\FixAtlasP{}), and TPE ($p_{\mathrm{Holm}}=\FixTpeP{}$) at the task level, outperforms seven of nine baselines under template-level sign-flip permutation testing ($p_{\mathrm{Holm}}\le\TmplFixAnaFlowP{}$), and attains the lowest nominal TT violation among all ten methods (\FixSpectraTTViol{}), while matching ADO-LLM-style ($\Delta=$ \nmneg{\FixAdoLlmDiff} points, \nmneg{\FixAdoLlmDiffCI}) and GLOVA-style ($\Delta=$ \nmneg{\FixGlovaDiff} points, \nmneg{\FixGlovaDiffCI}). Excluding the \NHeldFlagged{} unique held-out tasks flagged as the union of \NHeldDominated{} target-dominated by v1, \NHeldNearVOne{} within 15\% on shared targets, and \NHeldDegenerate{} small-gain or unity-follower application tasks (\cref{app:datasheet}) leaves \SensFixTasks{} tasks where the same top three methods lead under shared exchange (GLOVA-style \SensFixGlova{}, ADO-LLM-style \SensFixAdoLlm{}, \sys \SensFixSpectra{}). Complementing \cref{tab:factorial} in \cref{sec:cx-exp}, our four-arm $\lambda=0$ factorial confirms that optimizing at $c_{\mathrm{TT}}$ with early-exit verification alone closes \FacFEEOnlyPvt{} whereas adding active-set promotion reaches \FacFPromEEPvt{} ($\FacFPromWithEarlyExitDiff{}$ percentage points, $p_{\mathrm{Holm}}=\FacFPromWithEarlyExitP{}$).

\section{Per-Family Breakdowns and Cost Accounting}
\label{app:families}
\label{app:cost}

\begin{table}[ht]
\centering
\caption{Per-family fixed-topology closure (\%) on \benchH across \NHeldFamilies{} SKY130 circuit families under (a)~native baseline protocols (two independent runs) and (b)~shared Lazy Corner Exchange (three independent runs). Bold marks best and underline marks runner-up in each family.}
\label{tab:app-fam-all}
\textbf{(a) Fixed-topology sizing, native baseline protocols}\\[2pt]
\resizebox{\textwidth}{!}{\begin{tabular}{lrrrrrrrrrrrr}
\toprule
Method & Op-Amp & Amp & TIA & Mirror & LDO & Ref & Comp. & Filter & VCO & Latch & Schmitt & Op-Amp App. \\
\midrule
\sys (ours) & \textbf{50.00} & \textbf{50.00} & 40.00 & \textbf{100.00} & 30.00 & \underline{40.00} & \textbf{90.00} & \textbf{60.00} & \textbf{60.00} & \textbf{100.00} & 40.00 & \textbf{100.00} \\
AnalogCoder-style & 0.00 & \underline{37.50} & \textbf{70.00} & \underline{70.00} & 0.00 & 10.00 & 10.00 & 10.00 & 20.00 & 70.00 & 20.00 & \underline{90.00} \\
ADO-LLM-style & 20.00 & \textbf{50.00} & 50.00 & \textbf{100.00} & \textbf{50.00} & \textbf{50.00} & 50.00 & \underline{50.00} & \underline{50.00} & \textbf{100.00} & \underline{60.00} & 80.00 \\
AnaFlow-style & \underline{40.00} & \underline{37.50} & 50.00 & \textbf{100.00} & 20.00 & 0.00 & 50.00 & 40.00 & \textbf{60.00} & \underline{80.00} & 40.00 & 60.00 \\
Artisan-style & 20.00 & \textbf{50.00} & \textbf{70.00} & 30.00 & \underline{40.00} & \textbf{50.00} & 40.00 & 10.00 & \underline{50.00} & \textbf{100.00} & \underline{60.00} & 50.00 \\
AutoSizer-style & 30.00 & \underline{37.50} & 40.00 & \textbf{100.00} & 20.00 & 20.00 & 50.00 & 30.00 & 40.00 & 50.00 & 40.00 & 60.00 \\
ATLAS-style & 20.00 & 25.00 & 20.00 & 0.00 & 0.00 & 20.00 & 0.00 & 30.00 & 0.00 & 70.00 & \underline{60.00} & 30.00 \\
GLOVA-style & \textbf{50.00} & \underline{37.50} & 40.00 & \underline{70.00} & \underline{40.00} & 20.00 & \underline{70.00} & 0.00 & 40.00 & 60.00 & \underline{60.00} & 20.00 \\
TPE & 20.00 & \textbf{50.00} & 50.00 & 20.00 & 20.00 & 20.00 & 10.00 & 20.00 & \underline{50.00} & \underline{80.00} & \underline{60.00} & 30.00 \\
CMA-ES & 10.00 & \underline{37.50} & \underline{60.00} & 0.00 & 30.00 & \textbf{50.00} & 30.00 & 30.00 & \textbf{60.00} & 70.00 & \textbf{70.00} & 40.00 \\
\bottomrule
\end{tabular}
}\\[6pt]
\textbf{(b) Fixed-topology sizing, shared Lazy Corner Exchange}\\[2pt]
\resizebox{\textwidth}{!}{\begin{tabular}{lrrrrrrrrrrrr}
\toprule
Method & Op-Amp & Amp & TIA & Mirror & LDO & Ref & Comp. & Filter & VCO & Latch & Schmitt & Op-Amp App. \\
\midrule
\sys (ours) & 40.00 & \textbf{50.00} & 26.67 & \textbf{100.00} & 33.33 & 33.33 & \textbf{73.33} & \textbf{60.00} & \underline{66.67} & \textbf{100.00} & 46.67 & \textbf{100.00} \\
AnalogCoder-style & 6.67 & 33.33 & 33.33 & 73.33 & 0.00 & 6.67 & 6.67 & 20.00 & 33.33 & 60.00 & 20.00 & 60.00 \\
ADO-LLM-style & 40.00 & \textbf{50.00} & 40.00 & \textbf{100.00} & \underline{53.33} & 40.00 & 40.00 & \underline{53.33} & \textbf{73.33} & \textbf{100.00} & \underline{86.67} & \underline{80.00} \\
AnaFlow-style & \underline{46.67} & \underline{41.67} & 53.33 & 86.67 & 20.00 & 6.67 & 40.00 & 40.00 & 46.67 & \underline{93.33} & 73.33 & 60.00 \\
Artisan-style & 6.67 & \textbf{50.00} & \underline{60.00} & 66.67 & 40.00 & \textbf{53.33} & \underline{53.33} & 6.67 & 40.00 & \textbf{100.00} & \underline{86.67} & 46.67 \\
AutoSizer-style & 40.00 & 33.33 & 53.33 & \underline{93.33} & 20.00 & 26.67 & 33.33 & 20.00 & 60.00 & \textbf{100.00} & 33.33 & 66.67 \\
ATLAS-style & 13.33 & 25.00 & 6.67 & 26.67 & 6.67 & 20.00 & 13.33 & 40.00 & 6.67 & 86.67 & 60.00 & 33.33 \\
GLOVA-style & \textbf{53.33} & \underline{41.67} & \textbf{66.67} & 80.00 & \textbf{60.00} & \underline{46.67} & \underline{53.33} & 33.33 & 60.00 & \textbf{100.00} & \textbf{100.00} & 26.67 \\
TPE & 26.67 & \textbf{50.00} & 53.33 & 26.67 & 13.33 & 6.67 & 20.00 & 26.67 & 53.33 & \textbf{100.00} & \underline{86.67} & 40.00 \\
CMA-ES & 20.00 & \textbf{50.00} & \textbf{66.67} & 26.67 & 33.33 & 33.33 & 40.00 & 40.00 & 46.67 & \textbf{100.00} & 80.00 & 46.67 \\
\bottomrule
\end{tabular}
}
\end{table}

\begin{table}[ht]
\centering
\caption{Mean budget-charged condition units, LLM calls, thousands of tokens, and wall-clock minutes per cell on \benchH across three independent runs. Bold marks lowest and underline runner-up per track.}
\label{tab:app-cost}
% Wall (min): per-cell wall-clock. Units: budget-charged condition units, verifier simulations excluded.
\begin{tabular}{llrrrr}
\toprule
Track & Method & Units & Calls & kTokens & Wall (min) \\
\midrule
Fixed-topology & \sys (ours) & 197.08 & 3.85 & 21.51 & \underline{4.60} \\
 & AnalogCoder-style & \textbf{30.07} & 10.11 & 54.26 & \textbf{2.58} \\
 & ADO-LLM-style & \underline{176.48} & 4.48 & 23.31 & 7.21 \\
 & AnaFlow-style & 195.76 & 3.68 & 19.61 & 5.98 \\
 & Artisan-style & 216.32 & 1.61 & 7.94 & 6.64 \\
 & AutoSizer-style & 231.19 & 3.29 & 17.25 & 6.11 \\
 & ATLAS-style & 257.70 & \textbf{0.00} & \textbf{0.00} & 7.51 \\
 & GLOVA-style & 192.39 & \underline{1.00} & \underline{4.66} & 4.94 \\
 & TPE & 229.32 & \textbf{0.00} & \textbf{0.00} & 6.90 \\
 & CMA-ES & 232.81 & \textbf{0.00} & \textbf{0.00} & 5.83 \\
\midrule
End-to-end & \sys (ours) & 328.06 & 7.53 & 63.73 & 7.63 \\
 & AnalogCoder-style & \textbf{107.07} & 8.07 & 56.40 & \underline{6.53} \\
 & Gen+TPE & \underline{152.72} & 7.57 & 44.47 & 7.84 \\
 & AMSnet-KG-style (privileged) & 354.51 & \underline{1.79} & \textbf{6.83} & 7.53 \\
 & \sys\emph{-min} & 254.62 & \textbf{1.33} & \underline{14.51} & \textbf{4.91} \\
\bottomrule
\end{tabular}

\end{table}

\begin{figure}[ht]
\centering
\includegraphics[width=0.92\textwidth]{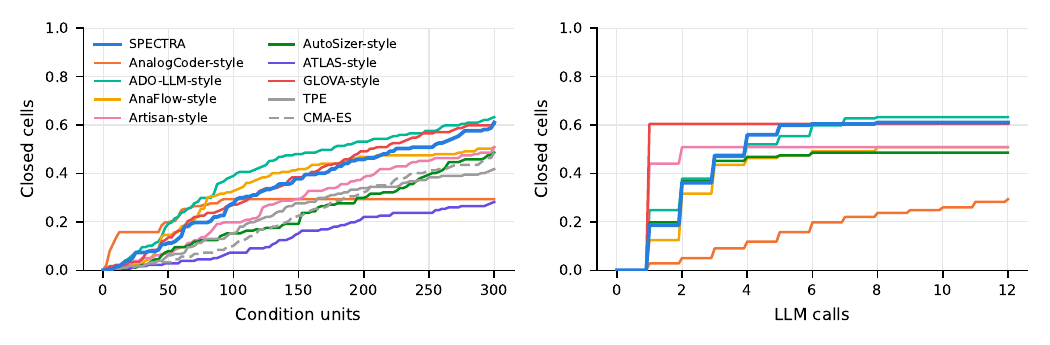}
\caption{Anytime closure trajectories on \benchH when all ten fixed-topology methods share \sys's Lazy Corner Exchange across three independent runs.}
\label{fig:app-anytime}
\end{figure}

\begin{figure}[ht]
\centering
\includegraphics[width=0.48\textwidth]{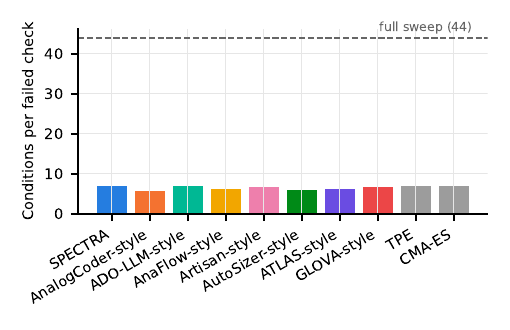}
\caption{Mean conditions simulated per rejected verification under batch early-exit checking vs.\ a 44-condition sweep.}
\label{fig:app-verify}
\end{figure}

\Cref{tab:app-fam-all} details per-family closure across all \NHeldFamilies{} SKY130 circuit families, while \cref{tab:app-cost} and \cref{fig:app-anytime,fig:app-verify} report per-cell compute costs and rejection efficiency. Under native baseline protocols (\cref{tab:app-fam-all}a), \sys achieves best or tied-best closure on nine of twelve families (amplifiers, op-amps, current mirrors, comparators, StrongARM latches, ring VCOs, active filters, and closed-loop op-amp applications, plus runner-up on LDOs and references).

\section{Corner-Forecast Accuracy, Matched Mismatch Yield, and AnalogGym Transfer}
\label{app:forecast}
\label{app:mc}
\label{app:analoggym}
\label{app:dev}

\begin{table}[ht]
\centering
\caption{Out-of-loop corner-forecast evaluation across \CxDesigns{} nominal-passing designs (\CxFailDesigns{} failing PVT) after $k$ observed non-TT corners. Bold marks best and underline runner-up.}
\label{tab:app-forecast}
\resizebox{\textwidth}{!}{%
\begin{tabular}{lrrrrrr}
\toprule
$k$ & Spearman $\rho$ & Top-3 recall (\%) & First fail (forecast) & First fail (prior) & First batch differs (\%) & All-zero forecast (\%) \\
\midrule
2 & 0.3902 & 25.34 & 3.21 & 3.45 & 26.60 & 71.80 \\
4 & \underline{0.5809} & \underline{31.19} & \underline{2.65} & \underline{3.29} & \underline{39.40} & \underline{59.80} \\
8 & \textbf{0.7350} & \textbf{51.71} & \textbf{2.09} & \textbf{2.82} & \textbf{44.60} & \textbf{52.60} \\
\bottomrule
\end{tabular}}
\end{table}

\textbf{Corner-forecast accuracy.} Across \CxDesigns{} nominal-passing designs (\cref{tab:app-forecast}), online ridge shift forecasting in \cref{eq:shift} raises rank correlation from \CxRhoTwo{} ($k=2$) to \CxRhoEight{} ($k=8$) and encounters the first failing corner earlier than the static prior at every horizon (\CxForecastFirstFailEight{} vs.\ \CxPriorFirstFailHeldEight{} at $k=8$), complementing the \EFourCases{}-fault localization results in \cref{tab:e4-faults}.

\begin{table}[ht]
\centering
\caption{Matched Pelgrom local-mismatch yield comparison (\%, \McSamples{} Monte Carlo samples at $c_{\mathrm{TT}}$) on tasks co-closed under \NPVT{}-corner PVT by both \sys and each top external baseline, overall and excluding dynamic-offset StrongARM latches.}
\label{tab:app-mc}
\small
\resizebox{\textwidth}{!}{%
\begin{tabular}{lrrrrrr}
\toprule
Baseline & Co-closed tasks & \sys yield (\%) & Baseline yield (\%) & Non-latch tasks & Non-latch \sys (\%) & Non-latch Baseline (\%) \\
\midrule
ADO-LLM-style & \textbf{12} & \textbf{67.75} & \textbf{69.08} & \textbf{9} & \textbf{87.78} & \textbf{89.11} \\
GLOVA-style & \underline{10} & 56.70 & 59.10 & \underline{7} & 77.71 & 81.14 \\
AnaFlow-style & \underline{10} & \underline{62.40} & \underline{64.70} & \underline{7} & \underline{85.86} & \underline{88.43} \\
AutoSizer-style & 8 & 53.00 & 54.37 & 5 & 80.20 & 82.40 \\
\bottomrule
\end{tabular}}
\end{table}

\textbf{Matched Pelgrom mismatch yield.} Across \sys's \McSpectraDesigns{} PVT-closed designs in the single-run Monte Carlo evaluation (\McSamples{} Pelgrom local-mismatch samples~\cite{pelgrom1989matching} per circuit), \McSpectraGeNinety{} exceed 90\% yield (\McSpectraYield{} unconditioned mean, reflecting \sys's $100.00\%$ PVT closure on offset-sensitive StrongARM latches whose mismatch yield is \McLatchYieldMin{}--\McLatchYieldMax{} across all sizers; \cref{app:profiles}). When compared strictly on identical tasks co-closed under \NPVT{}-corner PVT (\cref{tab:app-mc}), \sys matches every top baseline within $1.33$--$2.40$ percentage points and achieves \McCommonAdoLlmNonLatchSpectra{} non-latch yield alongside ADO-LLM-style (\McCommonAdoLlmNonLatchRow{}).

\begin{table}[ht]
\centering
\caption{AnalogGym third-party transfer suite (\NGymTasks{} certified tasks across \NGymTopologies{} three-stage amplifier topologies over three independent runs, shared Lazy Corner Exchange). Bold marks best and underline runner-up in each quality column.}
\label{tab:app-gym}
\resizebox{\textwidth}{!}{\begin{tabular}{lrrrrrrrrrrrr}
\toprule
Method & Closure (\%) & 95\% CI & TT (\%) & PVT (\%) & Viol. & Units & Calls & W & T & L & $p_\mathrm{Holm}$ & $p^\mathrm{PVT}_\mathrm{Holm}$ \\
\midrule
\sys (ours) & 48.39 & [31.25, 65.52] & 82.80 & \underline{28.89} & 1.5882 & 207.32 & 4.19 & -- & -- & -- & -- & -- \\
\midrule
AnalogCoder-style & 30.11 & [16.67, 44.09] & 53.76 & 15.56 & 2.4639 & 21.10 & 10.09 & 12 & 17 & 2 & 0.0901 & 1.0000 \\
ADO-LLM-style & \underline{55.91} & [45.56, 66.67] & \underline{89.25} & \underline{28.89} & 1.3473 & 184.33 & 4.92 & 4 & 17 & 10 & 1.0000 & 1.0000 \\
AnaFlow-style & 49.46 & [37.63, 60.42] & 83.87 & 20.00 & 1.6352 & 201.87 & 4.30 & 8 & 15 & 8 & 1.0000 & 1.0000 \\
Artisan-style & 48.39 & [36.56, 60.22] & 86.02 & 20.00 & \textbf{0.7017} & 213.46 & 1.54 & 5 & 22 & 4 & 1.0000 & 1.0000 \\
AutoSizer-style & \textbf{64.52} & [53.33, 76.04] & \textbf{94.62} & \textbf{37.78} & \underline{1.0375} & 172.70 & 2.43 & 3 & 17 & 11 & 0.0901 & 1.0000 \\
ATLAS-style & 6.45 & [0.00, 14.44] & 33.33 & 4.44 & 1.7404 & 289.69 & 0.00 & 19 & 12 & 0 & $<$0.0001 & 0.2813 \\
GLOVA-style & 44.09 & [32.22, 56.25] & 79.57 & 17.78 & 1.1952 & 218.01 & 1.00 & 9 & 16 & 6 & 1.0000 & 1.0000 \\
TPE & 23.66 & [13.79, 34.41] & 55.91 & 11.11 & 1.4869 & 259.41 & 0.00 & 15 & 12 & 4 & 0.0363 & 0.6563 \\
CMA-ES & 17.20 & [8.60, 26.04] & 48.39 & 4.44 & 1.3998 & 279.33 & 0.00 & 16 & 13 & 2 & 0.0018 & 0.5000 \\
\bottomrule
\end{tabular}
}
\end{table}

\textbf{AnalogGym transfer and pre-freeze development validation.} \Cref{tab:app-gym} reports the complete AnalogGym transfer comparison across three independent runs, where \sys closes \GymSpectraClosure{} (\GymSpectraTtsuccess{} nominal TT pass) and statistically outperforms ATLAS-style ($p_{\mathrm{Holm}}$ \GymAtlasP{}), CMA-ES ($p_{\mathrm{Holm}}=\GymCmaesP{}$), and TPE ($p_{\mathrm{Holm}}=\GymTpeP{}$), while AutoSizer-style reaches \GymAutoSizerClosure{} under shared Lazy Corner Exchange ($p_{\mathrm{Holm}}=\GymAutoSizerP{}$). Suite-level rankings correlate at Spearman $\rho=\SuiteSpearman{}$ ($p=\SuiteSpearmanP{}$) across all ten methods. On the disjoint pre-freeze \NDevTasks{}-task development split used solely to select multivariate TPE (\DevTpeClosed{} of \DevTpeCells{} tasks, \DevTpeClosure{}) over Latin-hypercube initialization (\DevLhsClosed{} of \DevLhsCells{} tasks, \DevLhsClosure{}), and on v1 development tasks (\VOneSpectraClosure{} vs.\ \VOneDirectClosure{}), all design choices preceded generation of \benchH.

\section{Qualitative Execution Traces}
\label{app:examples}
Below are two held-out fixed-topology execution traces extracted directly from logged cells.
{\sloppy% generated by scripts/qualitative_examples.py from logged cells; do not edit
\subsection{H-opamp-02: closed on all conditions}
The run used 3 model calls and 202 condition units; its final design came from the intent space.

{\footnotesize
\begin{verbatim}
PARAMS = {
    "gmid1": (16.0, 8.0, 22.0),
    "L1": (2.5, 0.5, 5.0),
    "L3": (2.0, 0.5, 5.0),
    "gmid3": (12.0, 5.0, 16.0),
    "L5": (1.5, 0.3, 3.0),
}

def lift(p, lut, spec):
    cl = spec["cl"]; iref = spec["iref"]
    k5 = 0.5
    itail = iref * k5
    i1 = itail / 2.0
    o1 = lut.size('n', p["gmid1"], p["L1"], i1, vds=0.5, vsb=0.25)
    o3 = lut.size('p', p["gmid3"], p["L3"], i1, vds=0.8)
    o5 = lut.size('n', 12.0, p["L5"], itail, vds=0.25)
    x = {"W1": o1.W, "L1": p["L1"], "W3": o3.W, "L3": p["L3"],
         "W5": o5.W, "L5": p["L5"], "k5": k5}
    gm1 = o1.gm
    gout = o1.gds + o3.gds
    A0 = gm1 / gout
    gbw = gm1 / (2 * PI * (cl + o1.cdd + o3.cdd))          # Hz
    p2 = o3.gm / (2 * PI * 2 * o3.cgg)
    pm = 90 - math.degrees(math.atan(gbw / p2)) - math.degrees(math.atan(gbw / (2 * p2)))
...
\end{verbatim}}

\begin{tabular}{@{}rrp{0.72\linewidth}@{}}
\toprule
Calls & Units & Step \\
\midrule
1 & 0 & model call \texttt{lift\_plan} \\
1 & 1 & first candidate in the intent space (5 of 7 variables) \\
1 & 13 & verification round 1: 4 conditions simulated, failing ss\_125C\_1.62V, sf\_-40C\_1.62V, sf\_125C\_1.62V \\
1 & 13 & search in the intent space: score 0.3976 $\to$ 0.4846, radius 0.4000, 4 active condition(s) \\
2 & 13 & model call \texttt{revise1} \\
2 & 17 & \textsc{Refine}: new search box over 5 parameters \\
2 & 157 & search in the intent space: score 0.4846 $\to$ 0.0541, radius 0.4000, 4 active condition(s) \\
3 & 157 & model call \texttt{revise2} \\
3 & 202 & verification round 2: 41 conditions simulated, all pass \\
3 & 202 & \textsc{Edit} accepted \\
\bottomrule
\end{tabular}

\subsection{H-tia-00: failed 9 conditions}
The run used 4 model calls and 296 condition units; it ended unverified and returned the best raw-polish candidate.

{\footnotesize
\begin{verbatim}
PARAMS = {
 "I1": (12e-6, 5e-6, 18e-6),
 "Isf": (6e-6, 2e-6, 12e-6),
 "gmid1": (14, 8, 20),
 "L1": (0.5, 0.25, 1.0),
 "L2": (1.0, 0.5, 2.0),
 "Rf": (400e3, 330e3, 600e3),
}

def lift(p, lut, spec):
    iref = spec.get("iref", 2e-6)
    I1, Isf = p["I1"], p["Isf"]
    cl, cpd = spec["cl"], spec["cpd"]
    o1 = lut.size('n', p["gmid1"], p["L1"], I1, vds=1.2)
    o2 = lut.size('p', 8.0, p["L2"], I1, vds=0.6)
    o5 = lut.size('n', 10.0, 0.15, Isf, vds=1.0)
    kb = I1 / iref
    ksf = Isf / iref
    x = {"W1": o1.W, "L1": p["L1"], "W2": o2.W, "L2": p["L2"], "kb": kb,
         "Wsf": o5.W, "ksf": ksf, "Rf": p["Rf"]}
    Rf = p["Rf"]
    gds_tot = o1.gds + o2.gds
    A = o1.gm / gds_tot
    cin = cpd + o1.cgg
...
\end{verbatim}}

\begin{tabular}{@{}rrp{0.72\linewidth}@{}}
\toprule
Calls & Units & Step \\
\midrule
1 & 0 & model call \texttt{lift\_plan} \\
1 & 1 & first candidate in the intent space (6 of 8 variables) \\
1 & 49 & global TPE stage (48 trials) \\
1 & 49 & search in the intent space: score 1.54 $\to$ 0.3017, radius 0.4000, 1 active condition(s) \\
2 & 49 & model call \texttt{revise1} \\
2 & 54 & verification round 1: 4 conditions simulated, failing ss\_-40C\_1.62V, ss\_125C\_1.62V, sf\_125C\_1.62V \\
2 & 86 & verification round 2: 4 conditions simulated, failing fs\_-40C\_1.62V \\
2 & 86 & \textsc{Edit} rejected \\
2 & 191 & search in the intent space: score 0.3017 $\to$ 0.3017, radius 0.2800, 5 active condition(s) \\
3 & 191 & model call \texttt{revise2} \\
3 & 221 & global TPE stage (5 trials) \\
3 & 221 & \textsc{Edit} rejected \\
3 & 261 & search in the intent space: score 0.3017 $\to$ 0.3017, radius 0.1960, 5 active condition(s) \\
3 & 261 & raw polish starts (39 units left) \\
4 & 261 & model call \texttt{raw\_revise3} \\
4 & 296 & search in the raw space: score 0.3017 $\to$ 0.3017, radius 0.0840, 5 active condition(s) \\
\bottomrule
\end{tabular}

\par}

\end{document}